\documentclass[twocolumn,superscriptaddress,aps,floatfix,preprintnumbers,amsmath,amssymb,prl,footinbib,10pt,longbibliography]{revtex4-1}
\usepackage[titletoc,toc,title]{appendix}
\usepackage[english]{babel}
\usepackage[hidelinks]{hyperref}
\usepackage[normalem]{ulem}
\usepackage{adjustbox}
\usepackage{amsfonts,amsmath,amssymb}
\usepackage{bm}
\usepackage{enumitem}
\usepackage{epsfig}
\usepackage{cancel}
\usepackage{centernot}
\usepackage{color}
\usepackage{comment}
\usepackage{contour}
\usepackage{flushend}
\usepackage{footmisc}
\usepackage{graphics}
\usepackage{graphicx}
\usepackage{mathrsfs}
\usepackage{mdframed}
\usepackage[normalem]{ulem}
\usepackage{pifont}
\usepackage{relsize}
\usepackage{shadowtext}
\usepackage{slashed}
\usepackage{soul}
\usepackage{subfigure}
\usepackage{tcolorbox}
\usepackage{textgreek}
\usepackage{titlesec}
\usepackage{titletoc}
\usepackage{verbatim}
\usepackage{xcolor}
\usepackage{xfrac}
\contourlength{0.2em}
\usepackage{orcidlink}
\usepackage{ragged2e} 

\definecolor{zima_blue}{HTML}{1393C1}
\definecolor{dark_red}{HTML}{8B0000}
\hypersetup{setpagesize=false,bookmarksnumbered=true,bookmarksopen=true,colorlinks=true,linkcolor=dark_red,urlcolor=dark_red,citecolor=dark_red,linktocpage=false}
\usepackage{graphicx}
\usepackage{bm}
\usepackage{booktabs}
\usepackage{xcolor}

\newcommand{\dd}{\mathrm{d}}
\newcommand{\av}[1]{\langle #1\rangle}
\newcommand{\Rea}{\operatorname{Re}}
\newcommand{\rv}{\bm{r}}
\newcommand{\xv}{\vec r}
\newcommand{\bv}{\bm{b}}
\newcommand{\nn}{\hat{\bm n}_\phi}

\newcommand{\N}{\mathcal N}

\newcommand{\RAApair}{R_{\rm AA}^{\rm pair}}
\newcommand{\pT}{p_{\rm T}}

\begin{document}

\title{Probing intrinsic nuclear many-body correlations through jet quenching}
\author{Hadi Mehrabpour}
\email{mehrabpour@fudan.edu.cn}
\affiliation{Institute of Modern Physics, Key Laboratory of Nuclear Physics and Ion-beam Application (MOE), Fudan University, Shanghai 200433, China}

\author{Fatemeh Elahi}
\email{elahi@kit.edu}
\affiliation{Institute for Theoretical Particle Physics (TTP), Karlsruhe Institute of Technology (KIT), 76128 Karlsruhe, Germany}
\affiliation{Institute for Astroparticle Physics (IAP), Karlsruhe Institute of Technology (KIT), Hermann-von-Helmholtz-Platz 1, 76344 Eggenstein-Leopoldshafen, Germany}
\affiliation{PRISMA$^+$ Cluster of Excellence and Mainz Institute for Theoretical Physics, Johannes Gutenberg University, 55099 Mainz, Germany}

\begin{abstract}
Jet quenching probes the matter created in nuclear collisions. We show that it also encodes nuclear structure beyond nucleon pairs. For binary hard production and additive opacity, we derive an exact hierarchy linking opacity moments to nuclear many-body densities. Ensembles with identical pair densities, rms sizes, and quadrupole shapes can exhibit different opacity fluctuations. Across four energy-loss models constrained by LHC jet measurements, loss–ellipticity correlations distinguish pair-matched heavy-nucleus ensembles even after matching size, ellipticity, and activity.
\end{abstract}
\preprint{MITP-26-078}
\maketitle

% =====================================================================
\textit{Introduction.}---Atomic nuclei are quantum many-body systems whose structure is
determined not only by the spatial distribution of nucleons but also
by their correlations. Collective deformation in medium-mass and
heavy nuclei~\cite{Bohr1975,Cline1986} and $\alpha$ clustering in
light nuclei~\cite{Ikeda1968,Freer2018,Ebran2012} represent distinct
manifestations of this organization. Nuclear density functional
theory~\cite{Bender:2003jk}, the Monte Carlo shell
model~\cite{Otsuka2022}, and the projected generator coordinate
method~\cite{Frosini2022a,Frosini2022b} provide microscopic descriptions
of collective nuclear structure, while \textit{ab initio} approaches,
including nuclear lattice effective field
theory~\cite{Epelbaum2012,Elhatisari2015,Elhatisari2017,Elhatisari2024}
and quantum Monte Carlo methods~\cite{Carlson2015,Lonardoni2017},
offer microscopic access to correlations in light nuclei.
This spatial information is encoded in a hierarchy of many-body
densities~\cite{Giacalone2023,Duguet2025,Bofos2026}.
Since lower-order densities do not generally determine higher-order ones, disentangling their contributions to experimental observables is essential for constraining nuclear many-body structure.

Relativistic nuclear collisions offer a means of addressing this
challenge by converting fluctuations of the initial nuclear geometry
into correlations among produced particles~\cite{Miller2007,Blaizot2014,
	Alver2010,Teaney2011,Heinz2013}. Measurements of anisotropic
flow~\cite{ALICE2018XeXe,ATLAS2020XeXe} and its correlation
with the mean transverse momentum~\cite{Bozek2016,Giacalone2020,
	Bozek2020,ATLAS2023vnpt,ALICE2022vnpt} have established sensitivity
to nuclear deformation~\cite{Giacalone2021a,Giacalone2021b,Jia2022,
	Jia2022x,Bally2022,Mehrabpour2023,STAR2024,Mehrabpour2026nl,
	Mehrabpour2026id}, while higher-order correlations probe cubic shape
invariants~\cite{Jia2022x,Mehrabpour2027,Nielsen2024}.
Recent $^{16}$O and $^{20}$Ne measurements at the
LHC~\cite{ALICE2026OONeNe,ATLAS2026OOflow,CMS2026OONeNe} extend these
opportunities to light nuclei~\cite{Broniowski2014,Summerfield2021,
	Giacalone2025,Mehrabpour2025,Mehrabpour2026,Liu2025}. However, different
nuclear properties can generate similar bulk collision
geometries~\cite{Mehrabpour2026geo}, motivating probes that access
nuclear structure beyond conventional geometric moments.

Jet quenching offers such a possibility through its sensitivity to
the matter encountered along a parton's trajectory. Originally
proposed to probe the quark-gluon plasma~\cite{Bjorken1982,Gyulassy1994,
	Baier1997a,Zakharov1996,Gyulassy2001,Arnold2002,Majumder2011,Cao2021},
partonic energy loss manifests itself in hadron
suppression~\cite{PHENIX2002,STAR2002}, dijet momentum
imbalance~\cite{ATLAS2010,CMS2011,ATLAS2023dijet}, and azimuthally
dependent jet yields~\cite{Shuryak2002,Gyulassy2001b,ATLAS2013jetv2,
	Zhang2013,Betz2014}. Hard--soft correlations~\cite{NoronhaHostler2016,
	Betz2017,Christiansen2016,Holtermann2023}, nuclear-structure-dependent
quenching~\cite{Heinz2005,vanderSchee2026}, and energy
correlators~\cite{Barata2026} further motivate investigating nuclear
correlations with hard probes. Recent light-ion
measurements~\cite{ATLAS2026OOdijet,ATLAS2026confOOjetvn,
	CMS2026OORAA,ALICE2026OORAA} provide new opportunities to explore
energy loss~\cite{Huss2021a,Huss2021b,Faraday2025x,Pablos2026,
	Bert2026,Karmakar2026} and collectivity in small
systems~\cite{Nagle2018,GrosseOetringhaus2024}. Yet it remains unclear
which orders of nuclear correlations are accessible through
jet quenching and whether jets can distinguish structures with
identical one- and two-body densities.

In this work, we establish an analytical connection between nuclear
many-body densities and jet opacity. For binary hard production and
additive deposition at fixed impact parameter, the mean opacity is
determined exactly by one- and two-body densities, whereas its $k$th
moment involves densities up to order $k+1$. We construct nuclear
ensembles with identical pair densities, orientations, and
second-moment tensors, demonstrating that their opacity fluctuations
nevertheless differ. Using four energy-loss models constrained by
LHC jet measurements, we show that loss--ellipticity correlations
retain sensitivity to nuclear structure in pair-matched heavy-nucleus
ensembles even after matching collision size, ellipticity, and
activity. In light
nuclei, at leading order, we find that these correlations contain a
part beyond bulk size in both $^{20}$Ne and $^{16}$O, whose harmonic
and magnitude depend on the nuclear input. Finally, we propose a jet angular
correlation for future measurements.

% =====================================================================
\textit{Density hierarchy.}---A nucleus with $A$ nucleons has normalized $k$-body densities $p^{(k)}(\xv_1,\dots,\xv_k)$ in three dimensions; averaging over orientations and projecting along the beam gives the transverse densities $p_{\perp}^{(k)}(\rv_1,\dots,\rv_k)$ (Supplemental Material~\cite{SM}, Sec.~\ref{sec:S1}). A jet is sensitive to these densities because the matter it crosses is built from the individual nucleons. Nucleus $X$ has the thickness $T_X(\rv)=\sum_ag(\rv-\rv_{Xa})$, where $\rv_{Xa}$ are the transverse nucleon positions and $g$ is a normalized Gaussian of width 0.5~fm. The average of a product of $k$ such thicknesses therefore involves $p_{\perp X}^{(n)}$ up to order $n=k$. In an additive medium $T=T_X+T_Y$, a parton produced at $\rv_0$ with direction $\nn$ sees an opacity, for which we introduce a general form that contains common path-length dependences~\cite{Baier1997a,Betz2014},
\begin{equation}
	J_{m,p}(\rv_0,\phi)=\int_0^\infty\dd\ell\;\ell^m\bigg[\frac{T(\rv_0+\ell\nn)}{1+\ell/\tau}\bigg]^p,
	\label{eq:J}
\end{equation}
where $\tau=0.6$~fm mimics longitudinal dilution, $m$ sets the path weighting and $p$ the dependence on the density. For $m=0$ each segment of the path counts by its density alone, as in a simple picture of collisional loss; for $m=1$ it is also weighted by the distance traveled, as for coherent medium-induced radiation~\cite{Baier1997a}. The hierarchy below holds for any $m$ but requires an opacity linear in the density, $p=1$, for which we write $J_m$, or simply $J$. Since $J$ is linear in $T$, $J=J_X+J_Y$. Hard production requires one nucleon from each nucleus, so its rate is $B=T_XT_Y$. All nucleons contribute to $T$.

At fixed impact parameter the nuclei are independent. Averages of $J$ are weighted by the rate, $\av{J}\equiv\av{J}_H=\av{BJ}/\av{B}$. The mean contains $T_XJ_X$: one nucleon at the vertex and one on the path. It is fixed by $p_{\perp}^{(1)}$ and $p_{\perp}^{(2)}$. Each further power of the opacity adds at most one nucleon of either nucleus, so that $\av{J^k}$ involves $p_{\perp X}^{(n)}$ and $p_{\perp Y}^{(n)}$ up to order $n=k+1$. The variance contains $T_XJ_X^2$, and for its difference between ensembles with equal $p_{\perp}^{(1)},p_{\perp}^{(2)}$ we derive
\begin{equation}
\begin{gathered}
\Delta{\rm Var}\,J=\!\sum_{X\ne Y}\!\frac{A(A-1)(A-2)}{\N}\!\int\!\dd^2r_0\frac{\dd\phi}{2\pi}\av{T_Y(\rv_0)}\\
\times\int\!\dd^2r_1\dd^2r_2\dd^2r_3\,\Delta p_{\perp X}^{(3)}\,g(\rv_0-\rv_1)\,j(\rv_2)\,j(\rv_3),
\end{gathered}
\label{eq:var}
\end{equation}
with $\N=\int\dd^2r_0\,\av{T_X}\av{T_Y}$ and $j(\rv)$ the opacity $J_m$ at $(\rv_0,\phi)$ due to one nucleon at $\rv$. This holds for any $m$ and at any fixed impact parameter, without expansion in quenching or deformation (Sec.~\ref{sec:Sparity}, Fig.~\ref{fig:Svariance}).

\begin{figure}[t]
\centering
\includegraphics[width=\columnwidth]{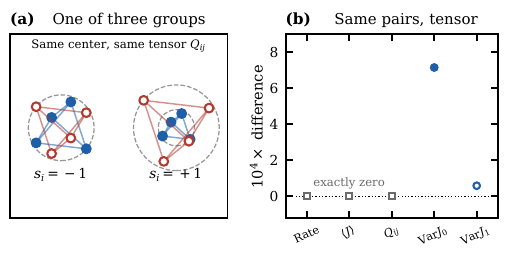}
\caption{Same pairs and same second-moment tensor, different opacity fluctuations: exact benchmark with $A=24$. (a) The two states of a nucleon group: opposite tetrahedra (filled, open) of equal or unequal radii. (b) Difference between $\lambda=\pm1$ in head-on collisions, relative to the value itself for the rate, the mean opacity and each component of the tensor $Q_{ij}$ at equal orientation, which agree identically, and in units of $\av{J}^2$ for the variance. $J_0$ and $J_1$ denote $m=0$ and $m=1$. Errors are numerical.}
\label{fig:1}
\end{figure}

\textit{Beyond conventional geometry.}---Does the third nucleon carry information that second-moment geometry lacks? We construct nuclei of 24 nucleons in three groups, each in one of two states $s_i=\pm1$ with probability $(1+\lambda s_1s_2s_3)/8$. Both states have the same center and the same tensor $Q_{ij}=\sum_ar_{a,i}r_{a,j}$, with $r_{a,i}$ the three-dimensional coordinates of nucleon $a$ [Fig.~\ref{fig:1}(a)], and any two $s_i$ are independent. Hence $\lambda=\pm1$ have identical complete $p^{(1)}$ and $p^{(2)}$ and the same distribution of orientations. At each orientation all configurations share the same $Q_{ij}$, and thus the same mean-square size and ellipticity. In head-on collisions with additive deposition, an observable built from these quantities, including their fluctuations and mutual correlations, cannot tell the ensembles apart. The mean opacity is also identical. Yet ${\rm Var}\,J$ differs by $(7.15\pm0.06)\times10^{-4}\av{J}^2$ at $m=0$, or 0.4\% of its value [Fig.~\ref{fig:1}(b)].
The difference arises because the jet path relates the positions of different nucleons. The tensor $Q_{ij}$ is a sum over single nucleons, whereas the opacity variance contains a joint weight for three nucleons: one at the production point and two along the path of the same jet. The benchmark is an existence proof: the nucleus is artificial, and the jet yields differ by only $4\times10^{-5}$. Nor are jets unique, since soft observables with higher radial moments or nonlinear entropy deposition also separate the ensembles (Sec.~\ref{sec:Sparity}).

\begin{figure*}[t]
\centering
\includegraphics[width=\textwidth]{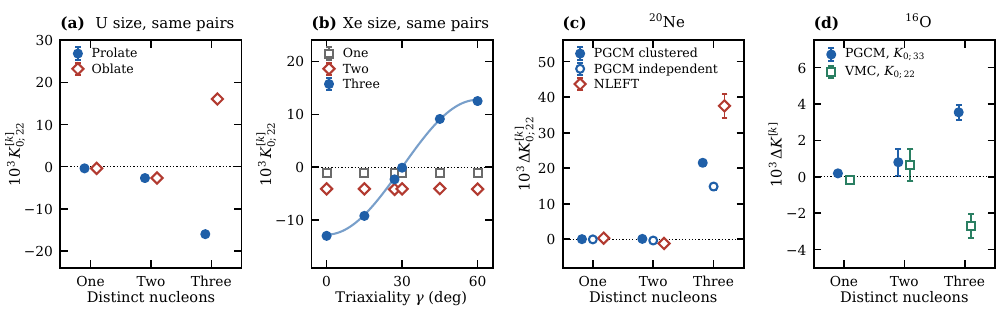}
\caption{Leading correlation of energy loss with ellipticity, in (d) also with triangularity, at $m=0$, resolved by the number of distinct nucleons. (a,b) Model ensembles with the size of (a) $^{238}$U and (b) $^{129}$Xe, $\beta_2=0.2$, whose complete pair densities do not depend on the triaxiality $\gamma$; curve, $\propto\cos3\gamma$. (c) $^{20}$Ne and (d) $^{16}$O configurations minus their pair-matched ensembles. In (d), $K_{0;33}$ is defined as $K_{0;22}$ with the triangular moment $\sum_ar_a^3e^{3i\varphi_a}$. Errors are numerical.}
\label{fig:2}
\end{figure*}

\textit{Loss--shape correlation.}---A correlation of the loss with the shape of the event also involves three nucleons and is larger. To first order in density fluctuations, an event's mean opacity, and with it a small loss, changes by the relative amount $\lambda_J=\sum_a[\kappa_0(r_a)-\av{\kappa_0}]$, with $\kappa_0$ the response to one nucleon (Sec.~\ref{sec:S2}). With the quadrupole moment $q=\sum_ar_a^2e^{2i\varphi_a}$, where $(r_a,\varphi_a)$ are transverse polar coordinates relative to the center of the nucleus, we introduce the loss--shape correlation
\begin{equation}
K_{0;22}=\av{\lambda_J|q|^2}/\av{|q|^2} .
\label{eq:K}
\end{equation}
The numerator is a product of three sums over nucleons. Its terms with one and two distinct nucleons are fixed by pairs; only the term with three, $K^{[3]}$, involves $p_{\perp}^{(3)}$. The contrast between ensembles with equal pairs is therefore a pure three-nucleon effect. It does not by itself identify a three-nucleon force: such forces can shape the inputs, but a common orientation alone also generates $p_{\perp}^{(3)}$.

Deformed nuclei provide such ensembles. We draw nucleons independently from a density with quadrupole deformation $\beta_2$ and triaxiality $\gamma$, linear in the shape tensor, and orient each nucleus randomly. The complete $p^{(1)}$ and $p^{(2)}$ are then the same for every $\gamma$, whereas the connected three-body density, generated by the common orientation, is proportional to $\cos3\gamma$ [End Matter, Eq.~\eqref{eq:EMtriplet}]. At leading order the three-nucleon term follows it, and $K_{0;22}\propto-\beta_2\cos3\gamma$ when deformation dominates; finite-$A$ terms modify the $\beta_2$ dependence (Sec.~\ref{sec:Sgauss}, Fig.~\ref{fig:Sana}). This is the known cubic invariant $\beta_2^3\cos3\gamma$ of soft three-particle correlations~\cite{Jia2022x,Mehrabpour2027}, divided by $\av{|q|^2}\propto\beta_2^2$. What is new is that a hard probe reaches it at identical pair densities. Prolate nuclei colliding side-on are both elliptic and large, hence less opaque. At the size of $^{238}$U~\footnote{The U-sized ensembles are a theoretical benchmark: they combine a large, controlled deformation with identical pair densities for the prolate and the oblate shape. The shape of $^{238}$U has been studied with soft observables in U+U collisions at RHIC~\cite{STAR2024}; predictions for jets there require a calibration of the loss at RHIC energies instead of the LHC calibration used below.} the three-nucleon term is $-0.0160$ for prolate and $+0.0161$ for oblate nuclei [Fig.~\ref{fig:2}(a)]. For $^{129}$Xe, data support a triaxial shape~\cite{ATLAS2023vnpt} and theory predicts $\gamma$ near $27^\circ$~\cite{Bally2022}, where the term nearly vanishes [Fig.~\ref{fig:2}(b)]. Most of this signal is bulk size: once the part of $\lambda_J$ that is linear in the mean-square radius of the event is removed, 7\% of the prolate--oblate difference remains at the size of U and 11\% at that of Xe [Sec.~\ref{sec:Sbulk}, Fig.~\ref{fig:Sbulk}(b)].

For realistic light nuclei we construct approximately pair-matched references: maximum-entropy ensembles that reproduce the binned pair density of the input without explicit higher-body interactions (Sec.~\ref{sec:Sneon}). For $^{20}$Ne configurations~\cite{Giacalone2025} the one- and two-nucleon terms agree within two standard errors [Fig.~\ref{fig:2}(c)]. The three-nucleon term differs by $0.0215\pm0.0009$ for PGCM densities sampled with four nucleons per cluster region, and by $0.0148\pm0.0008$ if nucleons are drawn independently from the intrinsic one-body density: imposed clusters enhance the signal but do not create it. For NLEFT it differs by $0.038\pm0.003$, with a single matched partner. In $^{16}$O the one- and two-nucleon terms also agree within two standard errors, whereas a three-nucleon term stands out for each input [Fig.~\ref{fig:2}(d)]: that of $K_{0;33}$, $0.0035\pm0.0004$, for clustered PGCM densities, and that of $K_{0;22}$, $-0.0027\pm0.0007$, for variational Monte Carlo (VMC) configurations~\cite{Lonardoni2017}. The other two are compatible with zero (Table~\ref{tab:Slabels}). The part of these terms beyond this linear size response is only 7\% of $K_{0;22}$ in clustered $^{20}$Ne, whose large elliptic signal mostly follows the size of the event, but 30--50\% of its smaller $K_{0;33}$. In $^{16}$O it is about 20\% of $K_{0;33}$ (PGCM) and 40--52\% of $K_{0;22}$ (VMC) [Figs.~\ref{fig:Sbulk}(c) and \ref{fig:Ssplit}].

\begin{figure*}[t]
	\centering
	\includegraphics[width=\textwidth]{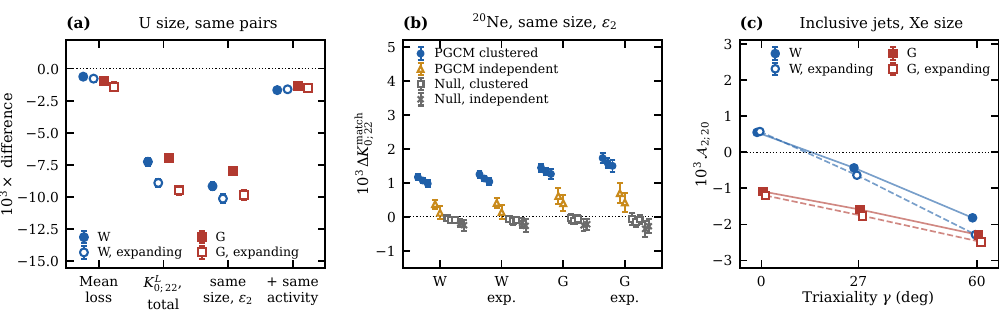}
	\caption{Model predictions at finite loss, 0--10\% collisions, for the four selected laws (W, wounded; G, geometric-mean medium; open symbols, with transverse expansion). (a) Difference between prolate and oblate ensembles of U size with identical pair densities. ``Mean loss'': relative difference of the average loss. The other three cases show the difference of the loss--shape correlation $K^L_{0;22}$: ``total'', for all events of the class; ``same size, $\epsilon_2$'', after both ensembles are reweighted to the same distribution of soft size and ellipticity; ``+ same activity'', with the amount of matter matched as well. (b) $\Delta K^L_{0;22}$ at matched size and ellipticity for $^{20}$Ne configurations minus pair-matched ensembles, for two samplings of the PGCM density, and null tests between pair-matched ensembles. (c) Inclusive-jet angular correlation, Eq.~\eqref{eq:A}, above 100~GeV, for Xe-sized model ensembles of very different $\gamma$ with identical pair densities, without matching. Errors are numerical.}
	\label{fig:4}
\end{figure*}

\begin{figure}[h!]
\centering
\includegraphics[width=\textwidth]{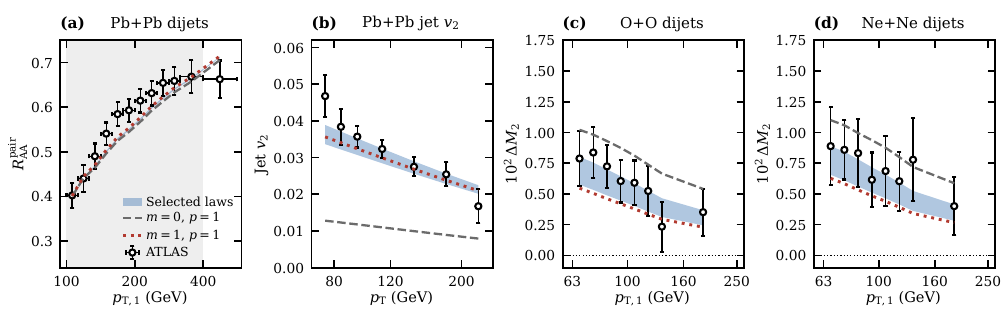}
\caption{Loss models and data. (a) Pb+Pb dijet yield relative to binary-scaled $pp$, $\RAApair$, 0--10\%, with the fitted region shaded and all laws nearly coinciding; (b) jet $v_2$ in 20--40\% Pb+Pb; (c,d) change $\Delta M_2=M_2^{AA}-M_2^{pp}$ of the dijet imbalance moment in central O+O and Ne+Ne. Jet radius 0.4 for dijets, 0.2 for $v_2$. Band: range of the four selected laws of Table~\ref{tab:Slaws}, not a confidence interval; dashed and dotted, $m=0$ and $m=1$ with $p=1$ in the static wounded medium. Data: ATLAS~\cite{ATLAS2023dijet,ATLAS2022jetvn,ATLAS2026OOdijet}; the errors of $\Delta M_2$ neglect correlations.}
\label{fig:3}
\end{figure}

\textit{Loss models constrained by data.}---Finite quenching requires a model. For a jet of transverse momentum $\pT$ we take a loss $\Delta E\propto\pT^\alpha\,\zeta\,J_{m,p}$, where $\zeta$ is a random factor with unit mean. The thickness $T$ now describes a participant medium, the sum (wounded, W) or the geometric mean (G) of the two participant thicknesses, beyond the additive case of the exact hierarchy. We fit the loss to the yield of dijets in central Pb+Pb collisions~\cite{ATLAS2023dijet} and compare it, without further fit, with the jet $v_2$ in Pb+Pb~\cite{ATLAS2022jetvn} and the dijet imbalance in O+O and Ne+Ne~\cite{ATLAS2026OOdijet} (End Matter, Fig.~\ref{fig:3}). The measured jet $v_2$ is more than twice that calculated with $m=0$, $p=1$, which shows the importance of path weighting; the data are described best with $m\simeq0.4$--1 and $p\simeq0.75$--1. From this range we select four laws, one for each medium with and without transverse expansion (Table~\ref{tab:Slaws}). They are broadly consistent with all three measurements. With these laws we now predict the correlation of the loss with the event shape.

\textit{Predictions at finite loss.}---Let $K^L_{0;22}$ be the relative covariance of the fractional loss $L$ of a jet recoiling from a 120-GeV tag with $|\epsilon_2|^2$, the squared eccentricity of the medium (Sec.~\ref{sec:Smatch}). Participant and centrality selection, geometric-mean deposition and $p\ne1$ bring in densities of all orders. Pairs then no longer fix the mean loss exactly, and the contrast is not a pure three-nucleon term; at equal pairs it still shows sensitivity beyond them. In 0--10\% collisions of U-sized nuclei, the mean losses of the prolate and oblate ensembles still agree within 0.14\% for all four laws [Fig.~\ref{fig:4}(a)]. Their loss--shape correlations differ by $\Delta K^L_{0;22}=-(7.0$--$9.5)\times10^{-3}$, at more than 20 standard errors. All quoted errors are numerical standard errors.

This difference could still be bulk geometry in another guise. We therefore reweight both ensembles to a common distribution of soft size and ellipticity, so that any loss that is a function of these variables cancels up to the matching resolution, which we test and correct for. The signal survives: $-(8.0$--$10.1)\times10^{-3}$ remains at the size of U and $-(5.5$--$8.4)\times10^{-3}$ at that of Xe (Fig.~\ref{fig:Smatch}). It is also less sensitive to the loss law (Sec.~\ref{sec:Smatch}). Most of the remainder follows the amount of matter, which varies within the class: with the activity matched too, $-(1.0$--$1.7)\times10^{-3}$ is left, at 6.9 or more standard errors.

The same test applies to light nuclei. For $^{20}$Ne, clustered PGCM configurations differ from three pair-matched ensembles by $(1.0$--$1.7)\times10^{-3}$ at matched size and ellipticity, at 8.6 or more standard errors for all four laws, while null contrasts stay below $0.4\times10^{-3}$ [Fig.~\ref{fig:4}(b)]. Independent sampling gives $(0.1$--$0.7)\times10^{-3}$: the correlation is sensitive to clustering. With the activity matched too, $(0.2$--$0.3)\times10^{-3}$ remains for the clustered configurations (Sec.~\ref{sec:Sneon}, Fig.~\ref{fig:Sne}).

\begin{figure*}[t]
\centering
\includegraphics[width=\textwidth]{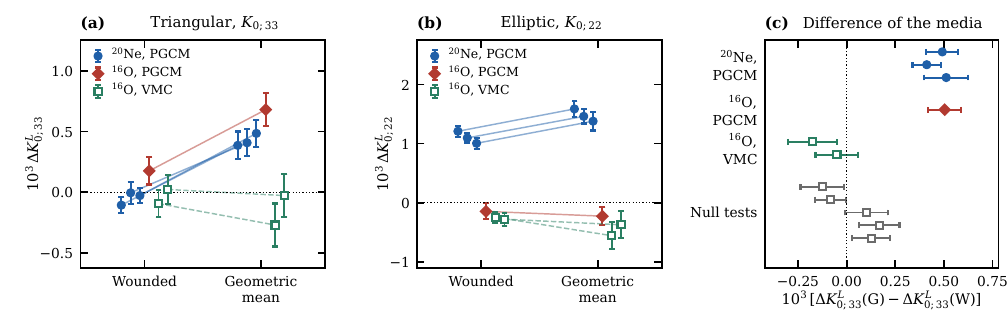}
\caption{Triangular loss--shape correlation as a probe of medium formation, 0--10\%. (a) $\Delta K^L_{0;33}$ at matched size and triangularity and (b) $\Delta K^L_{0;22}$ at matched size and ellipticity, nuclear input minus pair-matched ensembles, in the wounded (W) and the geometric-mean (G) medium; each point is the mean of the static and the expanding law. (c) Difference of the two media for $K^L_{0;33}$, with errors that include the correlation between them, and null contrasts between pair-matched ensembles.}
\label{fig:Smedia}
\end{figure*}

For clustered PGCM densities, the signal of $^{16}$O lives in the triangular channel, as at leading order [Fig.~\ref{fig:2}(d)]. We define $K^L_{0;33}$ by replacing $|\epsilon_2|^2$ with the squared triangularity $|\epsilon_3|^2$. In $^{16}$O, $\Delta K^L_{0;33}$ is positive for all four laws, $(0.3$--$0.9)\times10^{-3}$ at 2.8--6.4 standard errors, while $\Delta K^L_{0;22}$ is consistent with zero (Sec.~\ref{sec:Sneon}). At matched size and triangularity, $(0.6$--$0.8)\times10^{-3}$ remains in the geometric-mean medium, more than the $(0.4$--$0.5)\times10^{-3}$ of $^{20}$Ne, and no significant contrast in the wounded one for either nucleus. This difference between the two media reaches 4.5--5.9 standard errors for both nuclei and vanishes within errors for VMC configurations of $^{16}$O and in all null tests (End Matter, Fig.~\ref{fig:Smedia}). O+O collisions are thus a place where the triangular correlation can constrain nuclear clustering together with the formation of the medium.

\textit{Proposal for experiment.}---Correlating the momentum imbalance of photon- or $Z$-tagged jets~\cite{CMS2013photonjet,ATLAS2019photonjet,CMS2017Zjet}, a proxy for the energy loss, with the elliptic flow vector $V_2$ gives the most direct access to $K_{0;22}$, but requires more than ten times the expected samples. Inclusive jets are abundant. Their yield is correlated with $|V_2|^2$ already through binary production, so we use their direction $\phi$ instead. With $U=\Rea(e^{2i\phi}\epsilon_2^*)$ and $S$ the mean-square radius of the medium, we introduce
\begin{equation}
\mathcal A_{2;20}=\frac{{\rm cov}_j(U,S)}{\sqrt{\av{|\epsilon_2|^2}_j\,{\rm var}_j(S)}},
\label{eq:A}
\end{equation}
where $j$ denotes averages over inclusive jets. This is the jet counterpart of the soft correlation between $v_2^2$ and the event-wise mean transverse momentum $[\pT]$~\cite{Bozek2016,Giacalone2020}: one of the two flow vectors is replaced by the jet direction. The signal therefore arises from the path dependence of the energy loss. Without quenching, jets are isotropic at fixed geometry and $\mathcal A_{2;20}=0$, whatever the binary weights. In data, $\epsilon_2\to V_2$ and $S\to[\pT]$, which is larger for smaller sources and reverses the sign.

This observable is sensitive to triaxiality. For Xe-sized ensembles with identical pairs, it separates $\gamma=27^\circ$ from the prolate and oblate shapes by $(1.0$--$1.6)\times10^{-3}$ in the wounded medium and by $(0.5$--$0.7)\times10^{-3}$ in the geometric-mean one [Fig.~\ref{fig:4}(c)]. Including soft-particle noise, $3\sigma$ needs $(1$--$4)\times10^7$ jets above 100~GeV in the former and $5\times10^7$ or more in the latter. A one-month Xe+Xe run could produce $(0.9$--$2.5)\times10^7$, before trigger and reconstruction losses (Sec.~\ref{sec:Scounts}). At least 90\% of the contrast is carried by the size and ellipticity of the medium [Fig.~\ref{fig:SA}(a)]: like its soft counterpart, $\mathcal A_{2;20}$ probes the triaxiality of the nucleus, but through quenching.

\textit{Conclusions.}---We have connected jet quenching to the many-body structure of the colliding nuclei. For binary hard production and additive opacity, the moments of the opacity climb the hierarchy of nuclear densities: pairs fix the mean exactly, and the $k$th moment involves densities up to order $k+1$ in either nucleus. Nuclei that agree in their pair densities, orientations and second-moment tensors can therefore still differ in their opacity fluctuations, which carry information that conventional second-moment geometry cannot supply.

To follow this information into a realistic collision, we used loss models constrained by LHC jet data. Deformed nuclei with identical pairs then lose nearly the same energy on average, but their loss is correlated differently with the shape of the event. Part of this difference remains when size, ellipticity and activity are all matched, for each of the four loss laws. In light nuclei, the leading-order correlations of clustered $^{20}$Ne and of $^{16}$O also contain a part beyond bulk size, most visible where the signal driven by the size is weak. At finite loss, the signal of clustered $^{16}$O appears in the triangular correlation, which also distinguishes two ways of forming the medium.

These correlations can be explored in experiment. We propose to measure $\mathcal A_{2;20}$ in Xe+Xe collisions as a test of triaxiality, with nearly spherical Pb as reference. Since it vanishes without quenching, a signal beyond nonflow and reconstruction biases would show that the energy loss itself responds to the shape of the nucleus. Although we focused on the quadrupole deformation $\beta_2$ and the triaxiality $\gamma$, the approach is general: correlations of the loss with higher harmonics, such as $K_{0;33}$, open the way to other deformation parameters, including the octupole $\beta_3$ and the hexadecapole $\beta_4$. In the longer term, the momentum imbalance of photon- and $Z$-tagged jets~\cite{CMS2013photonjet,ATLAS2019photonjet,CMS2017Zjet,ATLAS2026gammajj} can give access to the opacity fluctuations of Eq.~\eqref{eq:var}. Together with an evolving medium and configurations from full many-body wave functions, such measurements would make jets a probe not only of the plasma but of the many-body structure of the nuclei that create it.

\textit{Acknowledgments.}---We are grateful to the workshop on Exotic Quarkonia in Heavy-Ion Collisions at MITP where this paper was initiated. HM is partially supported by the National Natural Science Foundation of China under Grant numbers 12347106, 12375133 and 12147101. FE is supported by the Cluster of Excellence “PRISMA++” funded by the
German Research Foundation (DFG) within the German
Excellence Strategy (Project No. 390831469). 

\textit{Data and code availability.}---The nuclear configurations are available as ancillary files of Ref.~\cite{Giacalone2025}. The ALICE and ATLAS values are taken from the HEPData records of Refs.~\cite{ALICE2024ese,ATLAS2023dijet,ATLAS2022jetvn,ATLAS2026OOdijet}. The analysis codes and the numerical results of this work are available from the authors upon reasonable request.

\bibliography{refs}

\clearpage
\onecolumngrid
\begin{center}
{\large\bf End Matter}
\end{center}

\twocolumngrid

\textit{Equality of the pair densities.}---We draw $A$ independent nucleons from
\begin{equation}
\rho_{\mathsf T}(\xv)=\rho_0(|\xv|)\big[1+f(|\xv|)\,\hat r^{\sf T}\mathsf T\hat r\big]
\label{eq:EMrho}
\end{equation}
and rotate the nucleus randomly. The shape tensor $\mathsf T$ has the eigenvalues $\cos(\gamma+2\pi k/3)$, $k=0,1,2$, and $f\propto\beta_2$ is small enough for positivity. For Gaussian nuclei the pair densities at different $\gamma$ agree only at leading order in the deformation; a density linear in $\mathsf T$ makes the agreement exact. From isotropic tensor averages we obtain $p^{(1)}=\rho_0$ and
\begin{align}
\frac{p^{(2)}}{\rho_0\rho_0}&=1+\tfrac{2}{15}\,{\rm tr}\,\mathsf T^2\,f_1f_2\,\mathcal P_2(c_{12}),\label{eq:EMpair}\\
\frac{p^{(3)}}{\rho_0\rho_0\rho_0}&=1+\tfrac{2}{15}\,{\rm tr}\,\mathsf T^2\sum_{a<b}f_af_b\,\mathcal P_2(c_{ab})\nonumber\\
&\quad+\tfrac{12}{35}\,{\rm tr}\,\mathsf T^3\,f_1f_2f_3\,\mathcal T_3,\label{eq:EMtriplet}
\end{align}
with $f_a=f(|\xv_a|)$, $c_{ab}=\hat r_a\cdot\hat r_b$, $\mathcal P_2$ the Legendre polynomial and $\mathcal T_3=c_{12}c_{23}c_{31}-\frac13(c_{12}^2+c_{23}^2+c_{31}^2)+\frac29$. Since ${\rm tr}\,\mathsf T^2=\frac32$ for every $\gamma$, the complete one- and two-body densities do not depend on $\gamma$. The last term is the connected density $C^{(3)}$. With ${\rm tr}\,\mathsf T^3=\frac34\cos3\gamma$ it changes sign between prolate ($\gamma=0$) and oblate ($\gamma=60^\circ$) nuclei. Hence $\Delta K=\Delta K^{[3]}$ is a contraction of the connected triplet density, which arises from the common orientation of independent nucleons (Sec.~\ref{sec:Sexact}).

\textit{Calibration of the loss.}---For each $(m,p)$ we fit the magnitude of the loss, the exponent $\alpha$ and the width of $\zeta$ to the yield of central Pb+Pb dijets relative to binary-scaled $pp$, $\RAApair$~\cite{ATLAS2023dijet} [Fig.~\ref{fig:3}(a)]. Without further fit, we compare with the jet $v_2$ in Pb+Pb~\cite{ATLAS2022jetvn}, which is sensitive to the path weighting, and with the dijet imbalance $M_2=\av{[(1-x_J)/(1+x_J)]^2}$, $x_J=p_{\rm T,2}/p_{\rm T,1}$, in O+O and Ne+Ne~\cite{ATLAS2026OOdijet}, whose change $\Delta M_2$ from $pp$ tests the loss in small systems [Fig.~\ref{fig:3}(c,d)].

\textit{Selection of the laws.}---The jet $v_2$ shows the importance of path weighting [Fig.~\ref{fig:3}(b)]: the measured values are more than twice those calculated with $m=0$, $p=1$, and the data are described best with $m\simeq0.4$--1 and $p\simeq0.75$--1. Two of the four laws selected from this range have $p=1$ (Sec.~\ref{sec:Slaw}). They are broadly consistent with the measured $\RAApair$, jet $v_2$ and $\Delta M_2$. The exponents are phenomenological and were selected with these data in view; the underlying mechanism of energy loss remains open. The $v_2$ data use a smaller jet radius (0.2) than the dijets (0.4); the preference for path weighting persists if the loss of these jets is increased by up to 50\% (Fig.~\ref{fig:Sradius}). The azimuthal modulation of low-momentum jets in shape-selected events~\cite{ALICE2024ese} is larger than in these laws and points to a stronger response to the shape (Sec.~\ref{sec:Slaw}).

\textit{Triangular correlation and medium formation.}---Figure~\ref{fig:Smedia} compares the triangular and the elliptic correlation in the two media. The matched $\Delta K^L_{0;33}$ of clustered PGCM densities is positive in the geometric-mean medium, at 3.1--4.9 standard errors, and consistent with zero in the wounded one, for both $^{20}$Ne and $^{16}$O [Fig.~\ref{fig:Smedia}(a)]. In contrast, $\Delta K^L_{0;22}$ of $^{20}$Ne is large in both media [Fig.~\ref{fig:Smedia}(b)]. The difference G$-$W of $\Delta K^L_{0;33}$, averaged over the static and the expanding laws and computed from the same collisions, is $(0.4$--$0.5)\times10^{-3}$ for the three $^{20}$Ne partners and for $^{16}$O, at 4.5--5.9 standard errors; for VMC and for the five null contrasts it is within 1.6 standard errors of zero [Fig.~\ref{fig:Smedia}(c)]. We introduced this difference after seeing the separate contrasts; clustered $^{16}$O is compared with one matched partner. The values for each law are given in Table~\ref{tab:Smedia}.

\clearpage
\onecolumngrid
\setcounter{secnumdepth}{1}\setcounter{equation}{0}\setcounter{figure}{0}\setcounter{table}{0}\setcounter{section}{0}
\renewcommand{\theequation}{S\arabic{equation}}
\renewcommand{\thefigure}{S\arabic{figure}}
\renewcommand{\thetable}{S\arabic{table}}
\renewcommand{\thesection}{S.\Roman{section}}
\renewcommand{\theHequation}{S\arabic{equation}}
\renewcommand{\theHfigure}{S\arabic{figure}}
\renewcommand{\theHtable}{S\arabic{table}}
\begin{center}
{\large\bf Supplemental Material 
	%for\\[2pt] ``Probing intrinsic nuclear many-body correlations through jet quenching''
}\\[4pt]
\end{center}

\section{Nuclear densities, orientations and transverse projection}\label{sec:S1}
We first define the densities used in the Letter. Let $\xv_{Xa}$, $a=1,\dots,A_X$, be the nucleon positions of nucleus $X$ relative to its center, with a probability density $p_X^{(A_X)}(\xv_1,\dots,\xv_{A_X})$ symmetric under permutations. Its normalized $k$-body marginals are~\cite{Giacalone2023,Duguet2025}
\begin{equation}
p_X^{(k)}(\xv_1,\dots,\xv_k)=\int\prod_{j=k+1}^{A_X}\dd^3r_j\,p_X^{(A_X)}(\xv_1,\dots,\xv_{A_X}),\qquad \int\prod_{j=1}^k\dd^3r_j\,p_X^{(k)}=1.
\end{equation}
We write $(A)_k=A(A-1)\cdots(A-k+1)$ for the number of ordered $k$-tuples of distinct nucleons. For the nuclear configurations and the tetrahedral benchmark (Sec.~\ref{sec:Sparity}) the center is the center of mass, $\sum_a\xv_{Xa}=0$. The quadrupole ensembles (Sec.~\ref{sec:Sexact}) are defined relative to a fixed point and are not recentered, which preserves the exact equality of their pair densities.

In a collision these densities are seen in projection. Each nucleus is rotated by $\mathcal R(\Omega_X)$, with $\Omega_X=(\varphi,\vartheta,\psi)$ distributed uniformly over SO(3) and independently for the two nuclei, and centered at $\mathbf c_1=-\bv/2$, $\mathbf c_2=+\bv/2$. With $\xv=(\rv,r_z)$, we define the transverse density entering the Letter as
\begin{equation}
p_{\perp X}^{(k)}(\rv_1,\dots,\rv_k)=\int_{SO(3)}\frac{\dd\varphi\,\sin\vartheta\,\dd\vartheta\,\dd\psi}{8\pi^2}\int\prod_{j=1}^k\dd r_{z,j}\;p_X^{(k)}\Big(\big\{\mathcal R^{-1}(\Omega)\,(\rv_j-\mathbf c_X,r_{z,j})\big\}_{j=1}^k\Big).
\label{eq:Sproj}
\end{equation}
The common rotation correlates the nucleons in the laboratory even if their intrinsic positions are independent. The integration over $r_z$ corresponds to a parton that moves transversely at midrapidity through a longitudinally boost-invariant medium~\cite{Bjorken1983}, whose dilution is described by $W_m(\ell)=\ell^m/(1+\ell/\tau)$. The orientation average is classical; quantum-mechanical angular-momentum projection also contains off-diagonal overlaps~\cite{Ring1980}.

\section{Response kernels and label decomposition}\label{sec:S2}
\textit{Kernels.}---To connect the densities with the jet we need the response of the opacity to a single nucleon. Hard production $B=T_1^hT_2^h$ and the medium $T=T_1^d+T_2^d$ follow from the thicknesses $T_X^w(\rv)=\sum_ag_w(\rv-\rv_{Xa})$ of the nuclei $X=1,2$, as in the Glauber model~\cite{Miller2007}, with Gaussian profiles $g_w$ of widths $h=d=0.5$~fm. Let $t_w(r)$ be the rotationally averaged thickness of one nucleon, normalized to one and smeared with $g_w$. For two equal nuclei at $\bv=0$ we define the rate and the opacity per nucleon,
\begin{equation}
n_0=\int\dd^2r_0\,t_h^2,\qquad n_1=2\int\dd^2r_0\,t_h^2\,\bar\jmath_0,\qquad \bar\jmath_n(r_0)=\int\frac{\dd\phi}{2\pi}\int_0^\infty\!\dd\ell\,W_m(\ell)\,t_d(\rv_0+\ell\nn)\cos n(\phi-\varphi_0),
\end{equation}
where $\rv_0$ is the production point and $\varphi_0$ its azimuth. Placing one nucleon at $\rv$ instead of its smooth density changes $\ln\av{J_m}_H$ and creates an azimuthal harmonic of $J_m$. For both we derive the kernel
\begin{equation}
\kappa_n(r)=\frac{1}{An_1}\!\int\!\dd^2r_0\Big\{2g_h(\rv_0-\rv)t_h\bar\jmath_n(r_0)\cos n\varphi_{\rv_0\rv}+t_h^2\,\ell_n(|\rv-\rv_0|)\cos n\varphi_{\rv-\rv_0,\rv}\Big\}-\frac{\delta_{n0}}{An_0}\!\int\!\dd^2r_0\,g_h(\rv_0-\rv)t_h(r_0),
\label{eq:Skappa}
\end{equation}
with $\ell_n(v)=\int\frac{\dd\phi}{2\pi}\int_0^\infty\dd\ell\,W_m(\ell)\,g_d(\ell\nn-\bm v)\cos n(\phi-\phi_v)$ and $\varphi_{\bm a\bm b}$ the angle between $\bm a$ and $\bm b$. The three terms are the role of the nucleon in hard production, its role as a medium source, and the change of the normalization. Such linear responses to density fluctuations are common for eccentricities~\cite{Blaizot2014,Blaizot2014a}. $K$ is of first order in the fluctuations; higher orders are included in the finite-loss calculation.

\textit{Second correlation.}---The kernel $\kappa_0$ enters $K_{0;22}$ of Eq.~\eqref{eq:K}. With $\kappa_2$ we introduce the correlation of the elliptic modulation of the loss, $\eta_2=\sum_a\kappa_2(r_a)e^{2i\varphi_a}$, with ellipticity and size, $\sigma=\sum_a(r_a^2-\av{r^2})$:
\begin{equation}
K_{2;20}=\frac{\av{\Rea(\eta_2q^*)\,\sigma}}{\sqrt{\av{|q|^2}\av{\sigma^2}}} .
\label{eq:SK2}
\end{equation}
The first index is the harmonic of the jet, the others those of the soft quantities. At finite loss $\epsilon_2$ is defined with the conventional minus sign, which reverses the sign of $K^L_{2;20}$ in Eq.~\eqref{eq:SKL}.

\textit{Labels.}---Both correlations are averages over three one-body functions $f,g,k$. The partition identity, Eq.~\eqref{eq:Spart}, gives $K=K^{[1]}+K^{[2]}+K^{[3]}$ by the number of distinct nucleons. Event by event, with $F=\sum_af_a$, $G=\sum_ag_a$ and $K_\Sigma=\sum_ak_a$, the three parts follow from subtracting coincident labels, as for flow cumulants~\cite{Bilandzic2011}:
\begin{equation}
\Sigma_1=\sum_af_ag_ak_a,\quad \Sigma_2=\sum_a(f_ag_a)K_\Sigma+\sum_a(f_ak_a)G+\sum_a(g_ak_a)F-3\Sigma_1,\quad \Sigma_3=FGK_\Sigma-\Sigma_1-\Sigma_2.
\end{equation}
The normalization is $\av{|q|^2}=A\int p_{\perp}^{(1)}r^4+(A)_2\int p_{\perp}^{(2)}z_1^2z_2^{*2}$ with $z=re^{i\varphi}$, and similarly for $\av{\sigma^2}$. Two independent identical nuclei at $\bv=0$ give the same $K$ as one of them. Contrasts are computed with kernels common to both ensembles.

\textit{Connected part.}---The three-nucleon part $K^{[3]}$ involves only the connected density. With the cumulant expansion~\cite{Kubo1962} $p_{\perp}^{(3)}=C_{\perp}^{(3)}+\sum p_{\perp}^{(2)}p_{\perp}^{(1)}-2p_{\perp}^{(1)}p_{\perp}^{(1)}p_{\perp}^{(1)}$, every disconnected term contains the average of one of $f,g,k$ with $p_{\perp}^{(1)}$. These averages vanish, for $\lambda_J$ and $\sigma$ by subtraction and for $\eta_2$ and $q$ by rotational invariance, so that $\int fgk\,p_{\perp}^{(3)}=\int fgk\,C_{\perp}^{(3)}$. The connected density also contains effects of the common center: $\sum_a\xv_a=0$ correlates otherwise independent nucleons with strength $-1/(A-1)$ and generates a triplet term of relative size $(A-2)/(A-1)$ with respect to the one-label term. We therefore always compare ensembles with the same $p_{\perp}^{(1)}$ and $p_{\perp}^{(2)}$.

\textit{Partition identity.}---The decomposition by labels is a special case of a general identity. For kernels $f_1,\dots,f_L$ acting on one nucleus, grouping equal labels gives~\cite{Borghini2001,Bilandzic2011}
\begin{equation}
\Big\langle\prod_{j=1}^{L}\sum_{a=1}^{A}f_j(\rv_a)\Big\rangle_0=\sum_{\pi\in\mathfrak P_L,\ |\pi|\le A}(A)_{|\pi|}\int\prod_{B\in\pi}\dd^2r_B\;p_{\perp}^{(|\pi|)}\big(\{\rv_B\}\big)\prod_{B\in\pi}\prod_{j\in B}f_j(\rv_B),
\label{eq:Spart}
\end{equation}
where $\mathfrak P_L$ is the set of partitions of $\{1,\dots,L\}$ and each block $B$ corresponds to one distinct nucleon. It holds for each nucleus separately, since the nuclei are independent at fixed $\bv$. The hard factor contributes one kernel to each nucleus, each $J_m$ and each additive mark one kernel to one nucleus. A moment with $j$ opacities and $q$ marks therefore reaches at most order $\min(A_X,1+j+q)$ in nucleus $X$. For a distribution of $\bv$, numerator and denominator are averaged with the same distribution.

\textit{First and second moments.}---Applied to the opacity, this identity yields the hierarchy of the Letter. With $b_h(\rv_0;\rv)=g_h(\rv_0-\rv)$, $j_m(\rv_0,\phi;\rv)=\int_0^\infty\dd\ell\,W_m(\ell)g_d(\rv_0+\ell\nn-\rv)$ and $\mathcal E_X[f_1,\ldots,f_L]$ the right-hand side of Eq.~\eqref{eq:Spart} for nucleus $X$, we derive
\begin{align}
\N&=\int\dd^2r_0\;\mathcal E_1[b_h]\,\mathcal E_2[b_h],\\
\av{J_m}_H&=\frac1\N\int\dd^2r_0\frac{\dd\phi}{2\pi}\sum_{X\neq Y}\mathcal E_X[b_h,j_m]\,\mathcal E_Y[b_h],\label{eq:Smean}\\
\av{J_mJ_{m'}}_H&=\frac1\N\int\dd^2r_0\frac{\dd\phi}{2\pi}\sum_{X\neq Y}\Big\{\mathcal E_X[b_h,j_m,j_{m'}]\,\mathcal E_Y[b_h]+\mathcal E_X[b_h,j_m]\,\mathcal E_Y[b_h,j_{m'}]\Big\}.\label{eq:Ssecond}
\end{align}
The mean contains at most two distinct nucleons of one nucleus and is fixed by $p_{\perp}^{(1)}$ and $p_{\perp}^{(2)}$. The second moment contains $\mathcal E_X[b_h,j_m,j_{m'}]$ and thus $p_{\perp}^{(3)}$; in general $\av{J_m^k}_H$ is fixed by $p_{\perp}^{(1)},\dots,p_{\perp}^{(k+1)}$. The two kernels may refer to opposite directions $\phi$ and $\phi+\pi$, which gives the covariance of the opacities along the paths of two back-to-back jets.

\textit{Higher orders.}---The argument extends to all orders. The connected density of order $k$ is~\cite{Kubo1962} $C_{\perp X}^{(k)}=\sum_{\pi\in\mathfrak P_k}(-1)^{|\pi|-1}(|\pi|-1)!\prod_{B\in\pi}p_{\perp X}^{(|B|)}$. If $p_{\perp}^{(j)}$ are matched for all $j<k$, a moment with at most $k$ kernels per nucleus differs only by a contraction of $\Delta C_{\perp X}^{(k)}$. Selection on activity, nonlinear deposition, and recentering or normalization event by event introduce all orders.

\section{Gaussian nuclei: cubic law and finite \texorpdfstring{$A$}{A}}\label{sec:Sgauss}
\textit{Rotational averages.}---For Gaussian nuclei the three-nucleon term can be calculated in closed form. We describe the quadrupole shape~\cite{Bohr1975} by the intrinsic covariance $R^2(I+\delta\,\mathsf T)$, $\delta=2\sqrt{5/4\pi}\,\beta_2$, with $\mathsf T$ of eigenvalues $\cos(\gamma+2\pi k/3)$, $k=0,1,2$. In a random orientation the transverse covariance is fixed by $\theta=\mathsf T_{xx}+\mathsf T_{yy}$ and $\mathsf q=\mathsf T_{xx}-\mathsf T_{yy}+2i\mathsf T_{xy}$; for large $A$, $q=AR^2\delta\,\mathsf q$ and $\sigma=AR^2\delta\,\theta$. From isotropy and ${\rm tr}\,\mathsf T=0$, ${\rm tr}\,\mathsf T^2=\frac32$, ${\rm tr}\,\mathsf T^3=\frac34\cos3\gamma$ we obtain
\begin{equation}
\av{|\mathsf q|^2}=\frac65,\qquad\av{\theta^2}=\frac15,\qquad\av{\theta|\mathsf q|^2}=\frac{12}{35}\cos3\gamma .
\label{eq:Srot}
\end{equation}
The last average is the cubic invariant known from soft correlations~\cite{Jia2022,Jia2022x,Mehrabpour2027}.

\begin{figure}[htb]
\centering
\includegraphics[width=0.669\textwidth]{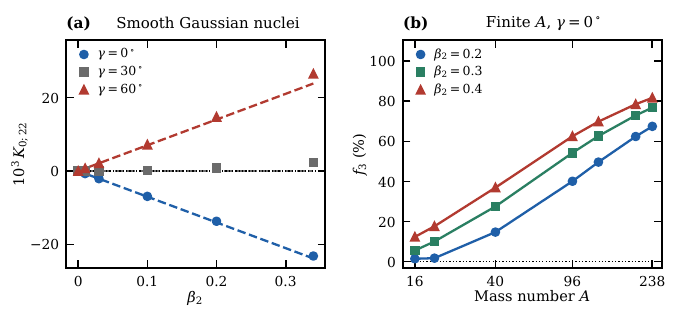}
\caption{(a) $K_{0;22}$ at $m=0$ for smooth Gaussian nuclei: full calculation (symbols) and leading response (dashed). (b) Share $f_3$ of the three-nucleon term at finite $A$, common width $R=1.6$~fm; $R=3.2$~fm in (a).}
\label{fig:Sana}
\end{figure}

\textit{Response.}---These averages determine the correlations once the response of the opacity to the shape is known. Let $\chi_m=-\partial\ln\av{J_m}_H/\partial\ln\av{r_\perp^2}$ for the variation of one nucleus, and $\omega_m=\partial\av{J_m\cos2\phi}_H/(\av{J_m}_H\,\partial\varepsilon)$ for a transverse covariance $R^2\,{\rm diag}(1+\varepsilon,1-\varepsilon)$ of one nucleus. Then $\lambda_J=-\frac12\chi_m\delta\,\theta$, $\eta_2=\frac12\omega_m\delta\,\mathsf q$, and we derive at leading order
\begin{equation}
K_{0;22}=-\frac{\chi_m\delta}{7}\cos3\gamma,\qquad K_{2;20}=\frac{\sqrt6}{7}\,\omega_m\delta\cos3\gamma .
\label{eq:Scubic}
\end{equation}
With $\sigma_X^2=R_X^2+h^2$, $v=\sigma_1^2\sigma_2^2/(\sigma_1^2+\sigma_2^2)$ and $u_X=v+R_X^2+d^2$, the mean opacity is $\av{J_m}_H=\sum_XA_X\,\mathcal I_m(u_X)$, $\mathcal I_m(u)=(2\pi u)^{-1}\int_0^\infty\dd\ell\,W_m(\ell)e^{-\ell^2/2u}$, whose derivative with respect to $\ln R_1^2$ at $R_1=R_2=R$ gives $\chi_m$. For $R=3.2$~fm, $\chi_0=0.389$, $\chi_1=0.195$, $\omega_0=0.050$ and $\omega_1=0.147$. Figure~\ref{fig:Sana}(a) compares the resulting slope $K_{0;22}/\beta_2=-0.0700\cos3\gamma$ at $m=0$ with the full calculation. At $\beta_2=0.2$ the full values are $-13.7\times10^{-3}$ (prolate) and $+14.7\times10^{-3}$ (oblate); at $\beta_2=0.34$ they differ from the leading law by $-3\%$ and $+11\%$, and higher invariants contribute $2.3\times10^{-3}$ at $\gamma=30^\circ$.

\textit{Finite $A$.}---Equation~\eqref{eq:Scubic} holds for large $A$; in a finite nucleus the terms with repeated labels contribute as well. At fixed orientation the nucleons are jointly Gaussian with covariance $\mathsf C_\perp(\delta_{ab}-1/A)$, where $-1/A$ enforces the center of mass. The averages over nucleons 2 and 3 at fixed $\rv_1$ follow from Wick's theorem and leave a quadrature over $\rv_1$, weighted with $\kappa_0(r_1)$, and an average over orientations. We define the share of the three-nucleon term as
\begin{equation}
f_3=\frac{|K^{[3]}|}{|K^{[1]}|+|K^{[2]}|+|K^{[3]}|}.
\end{equation}
It rises with $A$, because distinct triplets outnumber repeated labels [Fig.~\ref{fig:Sana}(b)]: for $\gamma=0$, $\beta_2=0.3$, $f_3$ is 5.6\% at $A=16$, 10.1\% at $A=20$, 62.7\% at $A=129$ and 76.8\% at $A=238$. An independent evaluation with Eq.~\eqref{eq:Skappa} reproduces all points within 0.1 percentage points, and doubling $R$ changes them by less than one.

\section{Exact pair-matched quadrupole ensembles}\label{sec:Sexact}
The equality of the pair densities is shown in the End Matter, Eqs.~\eqref{eq:EMpair} and \eqref{eq:EMtriplet}. Here we give the ensembles used in the calculations and the structure of the higher orders.

\textit{Construction.}---For the calculations we realize the density of Eq.~\eqref{eq:EMrho} with $\beta_2=0.2$ and a common Woods--Saxon profile~\cite{Woods1954}. At orientation $\Omega$ we construct the single-nucleon density
\begin{equation}
\rho_s(\xv|\Omega)=\rho_0(|\xv|)\big[1+s\,\kappa\,a_q(|\xv|)\,\hat r^{\sf T}\mathsf T_\Omega\hat r\big],\quad
\rho_0(|\xv|)=\frac{\mathcal C}{1+e^{(|\xv|-R_0)/a_0}},\quad a_q=\frac{\xv^{\,2}}{\xv^{\,2}+(0.2R_0)^2},\quad s=\pm1,
\label{eq:Srho}
\end{equation}
with $R_0=6.81$~fm, $a_0=0.55$~fm~\cite{STAR2024} and $\kappa=0.6662$ at the size of U, and $R_0=5.601$~fm, $a_0=0.492$~fm~\cite{Bally2022} and $\kappa=0.6654$ at that of Xe; a Bayesian analysis of LHC data uses nearly the same radius~\cite{Giacalone2026}. The tensor $\mathsf T_\Omega$ is $\mathsf T$ at $\gamma=0$, rotated randomly; its sign $s=+1$ is the prolate and $s=-1$, equivalent to $\gamma=60^\circ$, the oblate branch. The function $a_q$ makes the density regular at the origin.

The strength $\kappa$ follows from $\beta_2$, which is defined through the intrinsic covariance, as in Sec.~\ref{sec:Sgauss}. The angular average of Eq.~\eqref{eq:Srho} gives $\av{r_ir_j}=\frac13\av{\xv^{\,2}}_0\delta_{ij}+\frac{2}{15}s\kappa\av{\xv^{\,2}a_q}_0\mathsf T_{ij}$. Equating it to $\frac13\av{\xv^{\,2}}_0[I+2\sqrt{5/4\pi}\,\beta_2\,s\mathsf T]_{ij}$, we obtain
\begin{equation}
\kappa=5\sqrt{\frac{5}{4\pi}}\;\beta_2\,\frac{\av{\xv^{\,2}}_0}{\av{\xv^{\,2}a_q}_0},
\end{equation}
where $\av{\cdot}_0$ is the average with $\rho_0$. Since $a_q<1$ and $\kappa<1$, the density is positive. For the $A$-body density we obtain
\begin{equation}
p_\pm^{(A)}(\xv_1,\dots,\xv_A)=\int\dd\Omega\prod_{a=1}^{A}\rho_0(|\xv_a|)\big[1+t_a^\pm(\Omega)\big],\qquad t_a^\pm=\pm f(|\xv_a|)\,\hat r_a^{\sf T}\mathsf T_\Omega\hat r_a,\qquad f=\kappa a_q,
\label{eq:SPpm}
\end{equation}
with normalized Haar measure. Because $\int\dd^3r\,\rho_0t=0$, integrating out nucleons is exact at every order, and a numerical rotational quadrature verifies the one- and two-body identities to machine-level precision. The matching holds before the collision; conditioning on collision, centrality and hard production acts identically on both branches.

\textit{All-order structure.}---The same rotational averages show how the two branches differ at higher orders. The $k$-body density divided by $\prod\rho_0$ is $\av{\prod_{a\le k}(1+t_a)}_\Omega$. Rotational averages of $k$ factors $\mathsf T$ are polynomials in $I_2={\rm tr}\,\mathsf T^2=\frac32$ and $I_3={\rm tr}\,\mathsf T^3=\pm\frac34$ for the two branches. Orders $k=1,2$ contain no $I_3$, hence $p_+^{(1)}=p_-^{(1)}$ and $p_+^{(2)}=p_-^{(2)}$. Order three is proportional to $I_3$, hence $C_+^{(3)}=-C_-^{(3)}$. Order four contains only $I_2^2$, so that the connected four-body densities agree. The next connected difference is of order five, $\propto I_2I_3$.

\section{Exact benchmark at identical second-moment tensor}\label{sec:Sparity}
\textit{Opacity variance.}---We now turn from the loss--shape correlation to the variance of the opacity. Equations~\eqref{eq:Smean} and \eqref{eq:Ssecond} hold for the full thickness $T=T_1^d+T_2^d$ at any fixed $\bv$. In the second moment only $\mathcal E_X[b_h,j_m,j_m]$ contains three distinct nucleons of one nucleus. For two ensembles with equal $p_{\perp}^{(1)}$ and $p_{\perp}^{(2)}$ all other terms cancel, which gives Eq.~\eqref{eq:var} with $g(\rv_0-\rv)=b_h(\rv_0;\rv)$, $j(\rv)=j_m(\rv_0,\phi;\rv)$ and $\av{T_Y}=A_Y\int p_{\perp Y}^{(1)}b_h$. At equal pairs $\Delta p_{\perp}^{(3)}=\Delta C_{\perp}^{(3)}$.

\textit{Construction.}---To show that this term survives when the second-moment tensor is identical as well, we construct a second pair of ensembles. Three groups $i=1,2,3$ of eight point nucleons have reference radii $a_i=1.5$, 2.2 and 2.8~fm. In state $s_i=-1$, four nucleons sit at the vertices of a regular tetrahedron of radius $a_i$ and four at those of the opposite tetrahedron; in state $s_i=+1$ the two radii are $0.55\,a_i$ and $\sqrt{2-0.55^2}\,a_i$. For a regular tetrahedron of radius $a$, $\sum\xv=0$ and $\sum r_kr_l=\frac43a^2\delta_{kl}$, so that each group has zero dipole and $\sum r_kr_l=\frac83a_i^2\delta_{kl}$ in both states. Each group is rotated independently, all coordinates are multiplied by ${\rm diag}(\sqrt{0.8},\sqrt{0.95},\sqrt{1.25})$, and the nucleus is rotated randomly. The joint distribution of the states is $P_\lambda(s_1,s_2,s_3)=(1+\lambda s_1s_2s_3)/8$ with $|\lambda|\le1$.

\textit{Exact identities.}---The states are correlated only as a triplet. Any one or two of the $s_i$ are uniformly distributed for every $\lambda$, and one or two nucleons belong to at most two groups. The complete $p^{(1)}$ and $p^{(2)}$ are therefore independent of $\lambda$, while $\Delta p^{(3)}\propto\lambda$. At given rotations the tensor $\sum_ar_ir_j$ is the same for all states, and so are its projection, the mean-square radius, and $\epsilon_2$ in a head-on collision with additive deposition. Any observable that depends only on these quantities and on the orientations is blind to $\lambda$. Numerically the tensors agree to $3\times10^{-14}$~fm$^2$.

\begin{figure}[htb]
\centering
\includegraphics[width=\textwidth]{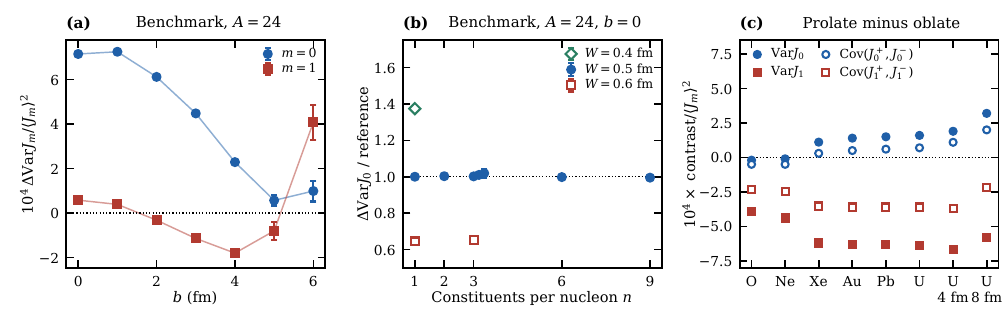}
\caption{Opacity variance in symmetric collisions. (a) Collisions of two benchmark nuclei with $A=24$ (Sec.~\ref{sec:Sparity}), $\lambda=+1$ minus $\lambda=-1$, against impact parameter; mean opacity and binary rate agree to better than $10^{-15}$. (b) The same collisions, head-on and at $m=0$, with $n$ constituents of width 0.2--0.4~fm per nucleon, relative to structureless nucleons of width $W=0.5$~fm; $W$ is the width of the average nucleon, and points at the same $n$ differ in the constituent width. (c) Three-nucleon contribution to the variance and to the covariance along opposite paths, $J^\pm=J(\phi),J(\phi+\pi)$, for collisions of two equal nuclei of the size given on the axis, prolate minus oblate at identical pair densities, $\beta_2=0.2$; impact parameter 0 unless stated. Errors are numerical.}
\label{fig:Svariance}
\end{figure}

\textit{Numerical values.}---The opacity variance, in contrast, depends on $\lambda$. We sum exactly over the $4\times4$ states of the two nuclei and integrate over rotations and vertices with common samples for both ensembles. Two independent codes give $\Delta{\rm Var}J_0/\av{J_0}^2=(7.15\pm0.06)\times10^{-4}$ and $(7.17\pm0.07)\times10^{-4}$ in head-on collisions, with $\av{J_0}=2.288$~fm$^{-1}$. Figure~\ref{fig:Svariance}(a) gives the dependence on impact parameter. With a linear loss law and a $\pT^{-6}$ spectrum, the head-on jet yields relative to binary scaling differ by $(3.7\pm0.1)\times10^{-5}$ at 63--100~GeV and $(3.2\pm0.1)\times10^{-5}$ above 100~GeV for $m=0$, and by less than $3\times10^{-6}$ for $m=1$.

\textit{Scope.}---The benchmark thus proves that the pair densities, the orientation and the second-moment tensor together do not determine the response of a hard probe. Soft observables with higher radial weights or nonlinear deposition can also distinguish the ensembles: the third cumulant of $\sum_ar_a^4$ in one nucleus differs by $9.4\times10^{-4}$ of the cubed mean, and the total entropy $\propto\int\sqrt{T_1T_2}$ by $(2.4\pm0.1)\times10^{-4}$.

\textit{Nucleons and partons.}---The result also holds for nucleons with internal structure. Nucleons enter only through the initial positions of the quarks and gluons that produce the jet and the medium. If each nucleon $a$ has an internal state $\xi_a$, independent of all other nucleons, the average over $\xi_a$ acts on each factor separately, and Eq.~\eqref{eq:var} holds with the average nucleon profile. Terms in which a nucleon occurs more than once change, but they are fixed by $p_{\perp}^{(1)}$ and $p_{\perp}^{(2)}$ and cancel between ensembles with equal pairs.

Figure~\ref{fig:Svariance}(b) tests this at $\bv=0$. Each nucleon consists of $n$ constituents of Gaussian width $w$, normally distributed around its center and recentered, with a spread chosen such that the average nucleon keeps the width $W$. At fixed $W$, $\Delta{\rm Var}J_0$ is the same for all $n$ and $w$ within the errors. The mean opacity grows by up to 9\%, equally in both ensembles, because a vertex lies preferentially in a dense region of its own nucleon. The contrast does depend on $W$, since a wider nucleon blurs the triplet structure.

\textit{Deformed ensembles.}---The same effect is present in deformed nuclei: Fig.~\ref{fig:Svariance}(c) shows the variance contrast of Eq.~\eqref{eq:var} between the prolate and oblate ensembles of Sec.~\ref{sec:Sexact}. It is of order $10^{-4}\av{J}^2$ at $m=0$ and $-(4$--$7)\times10^{-4}\av{J}^2$ at $m=1$. A second code gives $1.5(2)$ and $-6.6(2)$ for U and $0.9(2)$ and $-6.4(2)$ for Xe at $b=0$, in agreement. The covariance of the opacities along opposite paths, which enters the dijet imbalance, changes by a similar amount.

\section{Participant model and loss laws}\label{sec:Slaw}
\textit{Collisions.}---So far all nucleons act as sources of the medium. For the predictions at finite loss we use a participant medium, obtained from a Monte Carlo Glauber model~\cite{Miller2007} with the ingredients of T$_{\rm R}$ENTo~\cite{Moreland2015}. A nucleon pair at transverse distance $r$ collides with probability $1-\exp[-a\,e^{-r^2/(4h^2)}]$, with $a$ fixed by $\sigma_{NN}=7~{\rm fm}^2$. Wounded nucleons~\cite{Bialas1976} receive independent gamma weights of shape 1.6 and unit mean and are smeared with width $d=0.5$~fm, which gives the thicknesses $T_1$ and $T_2$. We use two media, $T_{\rm W}=T_1+T_2$ and $T_{\rm G}=2\sqrt{T_1T_2}$; the latter is the reduced thickness of T$_{\rm R}$ENTo at $p_{\rm T_R}=0$, up to normalization. Centrality is defined by the sum $M$ of the gamma weights (activity). Hard vertices are midpoints of colliding pairs with a Gaussian offset of width $h/\sqrt2$, 16 per event with 12 directions each, and events are weighted with $N_{\rm coll}$, which defines $\av{\cdot}_H$. The eccentricities are~\cite{Alver2010,Teaney2011} $\epsilon_n=-\int(z-z_c)^nT/\int|z-z_c|^nT$, and $S=\int|z-z_c|^2T/\int T$, with $z=x+iy$ and $z_c$ the centroid of the event.

\textit{Loss law.}---In these media the jet loses energy along its path. Path-length-dependent parametrizations of this type are widely used~\cite{Baier1997a,Betz2014}. We parametrize the loss of a jet of initial momentum $q$ as
\begin{equation}
\Delta E=\mu\Big(\frac{q}{150~{\rm GeV}}\Big)^\alpha\zeta\,\frac{J_{m,p}}{\av{J_{m,p}}_{\rm Pb}},
\label{eq:SJp}
\end{equation}
with $J_{m,p}$ of Eq.~\eqref{eq:J}, $\zeta$ gamma distributed~\cite{He2019} with unit mean and variance $\eta$, and $\av{\cdot}_{\rm Pb}$ the average in 0--10\% Pb+Pb collisions in the same medium. As a simple model of transverse expansion we replace $T(\rv)$ at path length $\ell$ by the self-similar form $T(\rv_c+(\rv-\rv_c)/\Lambda)/\Lambda^2$ about the centroid $\rv_c$ of the event, with $\Lambda^2=1+(0.5\,\ell)^2/S$. The exact hierarchy of Sec.~\ref{sec:S2} requires additive deposition by all nucleons, $p=1$, a static medium, and averages that do not select configurations. Here the wounding of nucleons, the geometric mean and the activity class bring in densities of all orders. That the mean losses at equal pairs still agree closely is a numerical result.

\textit{Calibration.}---The parameters $\mu$, $\alpha$ and $\eta$ are determined from dijet data. The mean, the variance and the covariance of $J_{m,p}$ along opposite directions define a joint law for the losses of the two jets with gamma marginals and a Gaussian copula. The measured $pp$ dijet density is folded with it, including the Jacobian, the reordering of the two jets and the ATLAS selection. For each $(m,p)$ and each medium, $\mu$, $\alpha$ and $\eta$ are fitted to the 110 bins of the ATLAS 0--10\% Pb+Pb dijet spectra~\cite{ATLAS2023dijet} with $100<p_{\rm T,1}<398$~GeV [Fig.~\ref{fig:3}(a)]. We use the HEPData tables; only the $pp$ spectrum in 398--562~GeV, which enters through feed-down, is read from the figure. Asymmetric systematic errors are symmetrized, and correlations between bins are neglected, so that the values of $\chi^2$ serve to compare laws. The fits give $\alpha=0.06$--0.11 with an error of about 0.09.

\textit{Selection of the exponents.}---The calibrated laws are compared, without a further fit, with the jet $v_2$ in 20--40\% Pb+Pb~\cite{ATLAS2022jetvn} (radius 0.2, seven intervals of 71--250~GeV) and with $\Delta M_2$ in 0--10\% O+O and Ne+Ne~\cite{ATLAS2026OOdijet} (eight intervals each); see Fig.~\ref{fig:3}(b--d) in the End Matter. $M_2$ is the mean square of the dijet asymmetry~\cite{ATLAS2010}. The model $v_2$ is the binary-weighted yield modulation relative to the event plane, with a local $q^{-5.5}$ spectrum. We varied $m$ between 0 and 1 and $p$ between 0.5 and 1 (Table~\ref{tab:Slaws}). For $p=1$ the $v_2$ data require $m=0.6$--1, depending on the medium; smaller $p$ makes small systems relatively more opaque. All laws with a summed $\chi^2$ below 20 for the 23 points of $v_2$ and $\Delta M_2$ have $m=0.4$--1 and $p=0.75$--1. From this group we chose four laws, one for each medium with and without expansion.

\begin{table}[htb]
\caption{Loss laws. Pb+Pb dijets: $\chi^2$ for $p_{\rm T,1}$ below (60 bins) and above (50 bins) 200~GeV, both fitted. Jet $v_2$ (7 points), O+O (8) and Ne+Ne (8): $\chi^2$ with diagonal errors and, in brackets, the best scale factor model/data. W, wounded; G, geometric mean.}
\label{tab:Slaws}
\begin{ruledtabular}
\begin{tabular}{lllccccccc}
Law&Medium&$(m,p)$&$\mu$ (GeV)&$\alpha$&$\eta$&Pb+Pb dijets&Jet $v_2$&O+O&Ne+Ne\\\hline
Static&W&$(0,1)$&31.5&0.07&1.23&114, 42&277 [0.34]&13.5 [1.34]&5.3 [1.26]\\
Static&W&$(1,1)$&29.2&0.10&0.76&105, 32&8 [0.92]&10.0 [0.66]&7.0 [0.66]\\
Static&G&$(0,1)$&31.5&0.07&1.17&114, 43&186 [0.46]&6.8 [1.22]&2.5 [1.16]\\
Static&G&$(0.8,1)$&29.7&0.10&0.79&107, 33&4 [1.00]&8.5 [0.69]&5.9 [0.69]\\
Static&G&$(1,1)$&28.8&0.11&0.65&105, 31&17 [1.14]&16.3 [0.56]&10.9 [0.57]\\
Static&W&$(0.5,0.5)$&30.0&0.09&1.01&108, 34&18 [0.85]&7.5 [1.25]&3.2 [1.19]\\
Static&G&$(0.25,0.6)$&30.6&0.08&1.10&110, 36&17 [0.85]&11.1 [1.31]&4.8 [1.25]\\\hline
I, static&W&$(0.8,0.85)$&29.6&0.10&0.86&107, 33&14 [0.87]&3.2 [0.83]&2.4 [0.82]\\
II, expanding&W&$(1,1)$&29.8&0.09&0.91&107, 33&4 [0.99]&8.1 [0.70]&5.8 [0.70]\\
III, static&G&$(0.5,0.75)$&30.1&0.09&0.95&108, 35&5 [0.95]&1.5 [1.00]&0.8 [0.97]\\
IV, expanding&G&$(0.6,1)$&30.7&0.07&1.02&110, 37&5 [0.95]&3.0 [0.85]&2.2 [0.83]\\
\end{tabular}
\end{ruledtabular}
\end{table}

\begin{figure}[htb]
\centering
\includegraphics[width=\textwidth]{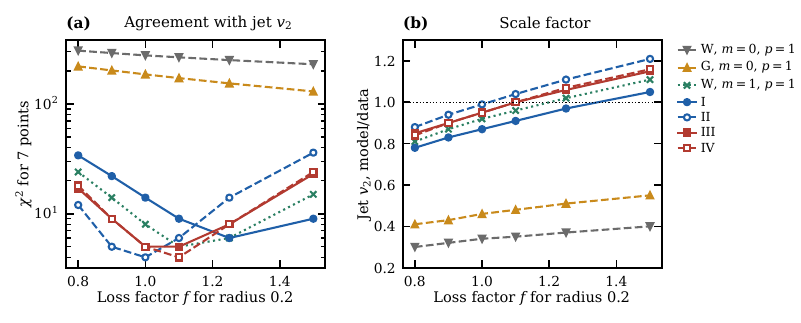}
\caption{Jet $v_2$ in 20--40\% Pb+Pb if jets of radius 0.2 lose $f$ times the energy of the calibration. (a) $\chi^2$ for 7 points; (b) best scale factor model/data. I--IV are the selected laws of Table~\ref{tab:Slaws}.}
\label{fig:Sradius}
\end{figure}

\textit{Jet radius.}---This comparison involves two jet radii: the dijet data are for jets of radius 0.4, the $v_2$ data for radius 0.2. In central Pb+Pb, ALICE finds no significant difference between the $R_{\rm AA}$ of the two radii~\cite{ALICE2020jets}, whereas ATLAS observes that dijet suppression decreases with increasing radius~\cite{ATLAS2024radius}. We therefore repeat the comparison with $v_2$ after multiplying $\mu$ by a factor $f$ for these jets (Fig.~\ref{fig:Sradius}). The preference for path weighting persists up to $f=1.5$. The selected laws describe $v_2$ with $\chi^2\le22$ for $f=0.9$ and $\chi^2\le9$ for $f=1.1$.

\textit{Shape-selected events.}---The path dependence can also be tested in events selected by their shape. ALICE has measured charged jets of radius 0.2 in 30--50\% Pb+Pb for events selected by their elliptic flow~\cite{ALICE2024ese}. In the data and in the model the ratio of yields in the elliptic and round classes is close to one, and the out-of-plane suppression is stronger in the elliptic class: the model gives an out-of-plane to in-plane ratio of 0.87--0.93 (round) and 0.83--0.91 (elliptic). Below 50~GeV, where the laws are extrapolated beyond their calibration region, the modulation in the data is larger, with ratios down to 0.65 and 0.62; $\chi^2$ is 18--22 and 79--95 for six points each. Low-momentum jets thus point to a response beyond one linear in the ellipticity.

\section{Finite quenching and matched soft geometry}\label{sec:Smatch}
\textit{Observables.}---With the loss laws fixed, we return to the correlations of Sec.~\ref{sec:S2}. With $\delta S=S-\av{S}_H$, we define at finite loss
\begin{equation}
K^L_{0;22}=\frac{\av{L\,|\epsilon_2|^2}_H}{\av{L}_H\av{|\epsilon_2|^2}_H}-1,\qquad
K^L_{2;20}=\frac{\av{L\,\Rea(\epsilon_2^*e^{2i\phi})\,\delta S}_H}{\av{L}_H\sqrt{\av{|\epsilon_2|^2}_H\av{\delta S^2}_H}} .
\label{eq:SKL}
\end{equation}
Here $L$ is the fractional loss of a jet recoiling from a tag of 120~GeV, evaluated at the tag momentum and averaged over $\zeta$; $L=1$ if the recoil jet falls below 20~GeV. These quantities are not expanded in density fluctuations. If $K^L$ depended on $p^{(1)}$ and $p^{(2)}$ alone, its contrast would vanish between the ensembles of Sec.~\ref{sec:Sexact}.

\textit{Matching.}---To separate these correlations from the bulk geometry, two ensembles are compared on the same distribution of $S$ and $Z=|\epsilon_2|^2$. Both samples are divided into $20\times20$ quantile bins of these variables and reweighted to the average of the two binned distributions. A further maximum-entropy weight~\cite{Jaynes1957}, close to one, makes the moments $\av{S}$, $\av{S^2}$, $\av{Z}$, $\av{Z^2}$, $\av{SZ}$ and $\av{S^2Z}$ exactly equal. On the matched events we define
\begin{equation}
\Delta K^{\rm match}_{0;22}=\frac{{\rm cov}_A(L,Z)-{\rm cov}_B(L,Z)}{\bar L_0\,\av{Z}},
\label{eq:Smatch}
\end{equation}
with $\bar L_0$ the mean loss of the two samples. A loss that is a common function $g(S,Z)$ cancels up to its variation within a bin. We determine $g$ by a cubic polynomial fit on one half of the event blocks, apply it to the other half, and subtract the leftover, at most $0.5\times10^{-3}$. In a second comparison the activity $M$ is matched too, with $12^3$ bins; the leftover is then at most $0.06\times10^{-3}$. Errors are from a jackknife~\cite{Efron1982} with 16 blocks, in which weights and responses are recomputed. The effective number of events after matching is $1.0\times10^5$ or more per ensemble.

\begin{figure}[htb]
\centering
\includegraphics[width=\textwidth]{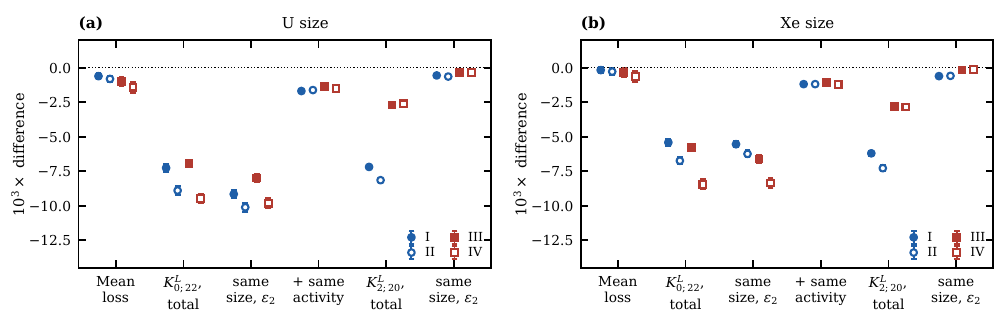}
\caption{Prolate minus oblate at identical pair densities, 0--10\%, for the laws I--IV of Table~\ref{tab:Slaws} and nuclei of the size of (a) U and (b) Xe: relative difference of the mean loss, and $\Delta K^L$ in total, at matched size and ellipticity, and with the activity matched as well. Jackknife errors.}
\label{fig:Smatch}
\end{figure}

\textit{Results.}---Figure~\ref{fig:Smatch} shows the contrasts between the prolate and oblate ensembles of Sec.~\ref{sec:Sexact} before and after matching. An earlier set of laws, $m=0,1$ at $p=1$ in both media, gives $-(9.1$--$15.3)\times10^{-3}$ in total and $-(10.6$--$11.0)\times10^{-3}$ at matched size and ellipticity for U. With these laws included, the matched contrast varies by a factor of 1.4, the total by 2.2. The total $\Delta K^L_{0;22}$ depends on the law, because larger $m$ and smaller $p$ reduce the sensitivity of the loss to the size of the source; at matched size and ellipticity this dependence is weaker. $\Delta K^L_{2;20}$ probes mainly the bulk geometry, which accounts for at least 87\% of it for the four laws.

\section{Pair-matched ensembles for neon and oxygen}\label{sec:Sneon}
\textit{Inputs.}---For light nuclei the partner with equal pairs has to be constructed for each nuclear input. We use the configurations of Ref.~\cite{Giacalone2025}: NLEFT pinhole samples~\cite{Elhatisari2017}, and samples of the PGCM density, either ``clustered'', with four nucleons per cluster region, or ``independent'', drawn from the intrinsic one-body density. For $^{16}$O we also use 6\,000 VMC configurations~\cite{Lonardoni2017}. All configurations are recentered and rotated at random.

\textit{Signed configurations.}---Among these inputs, the NLEFT configurations carry signs $w=\pm1$; for $^{20}$Ne, 13\,539 are positive and 6\,461 negative. All NLEFT averages are ratios $\sum_iw_iF_i/\sum_iw_i$, and in a collision the weight is the product of the two signs. The mean sign, 0.354 for one $^{20}$Ne nucleus and 0.125 for two, gives the 20\,000 configurations the statistical weight of about 2\,500 unsigned ones. In units of $10^{-3}$, the three-nucleon term of $K_{0;22}$ is $-0.27(1.15)$ for NLEFT and $-37.82(3.12)$ for its matched partner, hence the contrast $37.55(3.33)$ in Table~\ref{tab:Slabels}. A second estimator, with one ratio over all configurations and up to 960 orientations, gives 36.4, and bootstrap and jackknife errors~\cite{Efron1982} agree with the quoted one. The quoted error is statistical and refers to one matched partner; autocorrelations and lattice systematics come in addition.

\textit{Matched ensembles.}---For each input we construct an ensemble $p^{(A)}\propto\exp[-\sum_{a<b}\Phi(|\xv_a|,|\xv_b|,\hat r_a\cdot\hat r_b)]$ with $\sum_a\xv_a=0$, and determine $\Phi$ iteratively until the binned pair density $p^{(2)}(|\xv_1|,|\xv_2|,c_{12})$ agrees with that of the input. This is the distribution of maximum entropy~\cite{Jaynes1957} at the given pair density: it contains the higher correlations implied by the pairs and by recoil, and no others. Ensembles A and C (clustered) and D (independent) use $14\times14\times9$ bins, B and E use $18\times18\times11$. The total-variation distance to the input pair density is 0.002--0.004, not larger than its sampling noise, and the rms radii agree within 0.2\%. A closure ensemble is constructed from A, and one from D, by the same procedure. Contrasts between A, B, C and the closure of A, and between D, E and the closure of D, vanish for an exact inversion; these null contrasts measure the uncertainty of the inversion, which comes in addition to the jackknife errors.

\textit{Leading response.}---For the inputs and their matched partners, Table~\ref{tab:Slabels} gives the contrasts of Eq.~\eqref{eq:K} by the number of distinct nucleons. The one- and two-nucleon terms agree within two standard errors, as they must for matched pairs, and the difference is in the three-nucleon term. About 65--75\% of the $^{20}$Ne contrast is present without imposed clusters.

\begin{table}[htb]
\caption{Leading response at $m=0$ by the number of distinct nucleons, nuclear input minus pair-matched ensemble, in units of $10^{-3}$, with block errors.}
\label{tab:Slabels}
\begin{ruledtabular}
\begin{tabular}{lllccc}
&&&One&Two&Three\\\hline
$^{20}$Ne&NLEFT&$K_{0;22}$&$0.31(0.22)$&$-1.19(0.63)$&$37.55(3.33)$\\
$^{20}$Ne&PGCM clustered&$K_{0;22}$&$0.03(0.10)$&$0.10(0.33)$&$21.53(0.88)$\\
$^{20}$Ne&PGCM independent$-$D&$K_{0;22}$&$-0.02(0.08)$&$0.35(0.58)$&$14.21(1.38)$\\
$^{20}$Ne&PGCM independent$-$E&$K_{0;22}$&$-0.04(0.05)$&$-0.36(0.52)$&$14.84(0.84)$\\
$^{16}$O&PGCM clustered&$K_{0;22}$&$0.10(0.15)$&$0.11(0.50)$&$-0.13(0.46)$\\
$^{16}$O&PGCM clustered&$K_{0;33}$&$0.19(0.11)$&$0.80(0.75)$&$3.54(0.41)$\\
$^{16}$O&VMC&$K_{0;22}$&$-0.18(0.23)$&$0.64(0.88)$&$-2.72(0.65)$\\
$^{16}$O&VMC&$K_{0;33}$&$0.06(0.22)$&$0.31(0.82)$&$0.66(0.58)$\\
\end{tabular}
\end{ruledtabular}
\end{table}

\begin{figure}[htb]
\centering
\includegraphics[width=\textwidth]{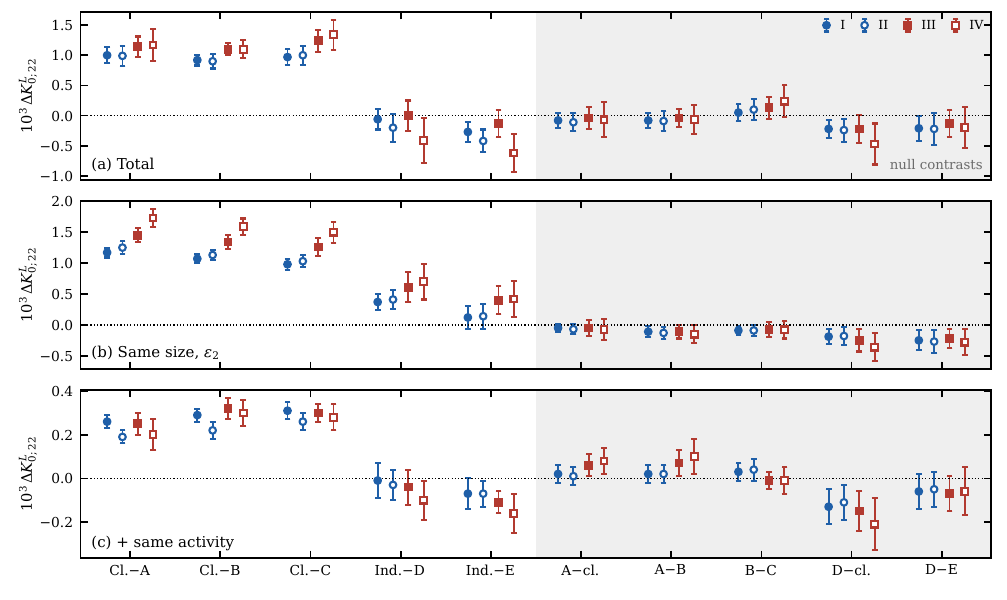}
\caption{$^{20}$Ne, 0--10\%: $\Delta K^L_{0;22}$ for the laws I--IV of Table~\ref{tab:Slaws}, (a) in total, (b) at matched size and ellipticity, and (c) with the activity matched as well. Cl.\ and Ind.\ denote the clustered and independent PGCM samples, A--E their pair-matched ensembles, and A$-$cl., D$-$cl.\ the contrasts with the closure ensembles. Shaded: null contrasts. Jackknife errors.}
\label{fig:Sne}
\end{figure}

\textit{Elliptic channel at finite loss.}---We now use the same ensembles in collisions with the four loss laws. The clustered $^{20}$Ne configurations and their partners were each used in $1.9\times10^7$ collisions, of which about $3.2\times10^6$ are in the 0--10\% class, the independent ones and their partners in $3.8\times10^6$. At matched size and ellipticity the clustered configurations differ from A, B and C by $(1.0$--$1.7)\times10^{-3}$ in all twelve comparisons, at 8.6 or more standard errors (Fig.~\ref{fig:Sne}); the comparisons share the input sample. All null contrasts are at most $0.36\times10^{-3}$ and within 1.8 standard errors. With activity matched as well, $(0.2$--$0.3)\times10^{-3}$ remains, at 3.0 or more standard errors, against null contrasts of up to $0.1\times10^{-3}$ for the clustered partners. A further estimate of the uncertainty of the inversion comes from a test with $m=0,1$ at $p=1$: two matched ensembles whose one- and two-body moments are in addition equalized by weights differ by $(0.2$--$0.6)\times10^{-3}$ at matched activity, comparable to this remainder. For independent sampling the matched contrasts are $(0.1$--$0.7)\times10^{-3}$, below three standard errors. For NLEFT, studied with $m=0,1$ at $p=1$, the errors are about $2\times10^{-3}$; a larger set of configurations is needed to resolve a signal of the size found for clustered PGCM. For $^{16}$O, $\Delta K^L_{0;22}$ at matched size and ellipticity is between $-0.1$ and $-0.3\times10^{-3}$ for clustered PGCM, within 1.6 standard errors, and between $-0.2$ and $-0.6\times10^{-3}$ for VMC, at 1.6--2.7 standard errors.

\textit{Triangular channel at finite loss.}---The triangular channel is analyzed in the same way. $K^L_{0;33}$ is defined as $K^L_{0;22}$ in Eq.~\eqref{eq:SKL} with $|\epsilon_3|^2$ in place of $|\epsilon_2|^2$, and the matching is carried out in $S$ and $|\epsilon_3|^2$. Each $^{16}$O ensemble was also used in $1.9\times10^7$ collisions. Without matching, the contrast of clustered $^{16}$O is $0.32(0.10)$, $0.35(0.13)$, $0.70(0.11)$ and $0.90(0.15)\times10^{-3}$ for laws I--IV; the corresponding null contrasts are within 2.4 standard errors. The matched contrasts are given in Table~\ref{tab:Smedia} and discussed in the End Matter [Fig.~\ref{fig:Smedia}]. With the activity matched as well, the contrast of $^{20}$Ne is $-(0.1$--$0.3)\times10^{-3}$ for all laws, and that of $^{16}$O at most $0.1\times10^{-3}$.

\begin{table}[htb]
\caption{$\Delta K^L_{0;33}$ at matched $S$ and $|\epsilon_3|$ in units of $10^{-3}$, 0--10\%, for the laws of Table~\ref{tab:Slaws}, and the difference between the two media averaged over the static and expanding laws. For $^{16}$O, first and second denote the two pair-matched partners of VMC. Lower part: null contrasts. Jackknife errors.}
\label{tab:Smedia}
\begin{ruledtabular}
\begin{tabular}{lccccc}
&I (W, static)&II (W, expanding)&III (G, static)&IV (G, expanding)&G$-$W\\\hline
$^{20}$Ne, clustered$-$A&$-0.13(0.06)$&$-0.08(0.07)$&$0.37(0.10)$&$0.40(0.13)$&$0.49(0.08)$\\
$^{20}$Ne, clustered$-$B&$-0.03(0.09)$&$0.02(0.09)$&$0.40(0.10)$&$0.41(0.12)$&$0.41(0.07)$\\
$^{20}$Ne, clustered$-$C&$-0.06(0.06)$&$0.00(0.06)$&$0.46(0.10)$&$0.51(0.13)$&$0.51(0.11)$\\
$^{16}$O, clustered&$0.18(0.11)$&$0.17(0.12)$&$0.60(0.12)$&$0.75(0.15)$&$0.50(0.09)$\\
$^{16}$O, VMC$-$first&$-0.07(0.11)$&$-0.12(0.12)$&$-0.23(0.15)$&$-0.31(0.20)$&$-0.18(0.12)$\\
$^{16}$O, VMC$-$second&$0.02(0.11)$&$0.02(0.12)$&$-0.02(0.15)$&$-0.03(0.20)$&$-0.05(0.11)$\\\hline
$^{20}$Ne null, A$-$closure&$0.08(0.13)$&$0.09(0.14)$&$-0.02(0.13)$&$-0.05(0.18)$&$-0.13(0.11)$\\
$^{20}$Ne null, A$-$B&$0.10(0.09)$&$0.10(0.10)$&$0.03(0.09)$&$0.01(0.13)$&$-0.08(0.08)$\\
$^{20}$Ne null, B$-$C&$-0.03(0.08)$&$-0.01(0.09)$&$0.06(0.11)$&$0.09(0.14)$&$0.10(0.11)$\\
$^{16}$O null, first$-$closure&$0.12(0.08)$&$0.16(0.09)$&$0.27(0.11)$&$0.35(0.14)$&$0.17(0.10)$\\
$^{16}$O null, first$-$second&$0.09(0.08)$&$0.14(0.09)$&$0.21(0.14)$&$0.28(0.17)$&$0.13(0.10)$
\end{tabular}
\end{ruledtabular}
\end{table}

\section{Bulk size and the remainder of the loss--shape correlation}\label{sec:Sbulk}
\begin{figure}[htb]
\centering
\includegraphics[width=\textwidth]{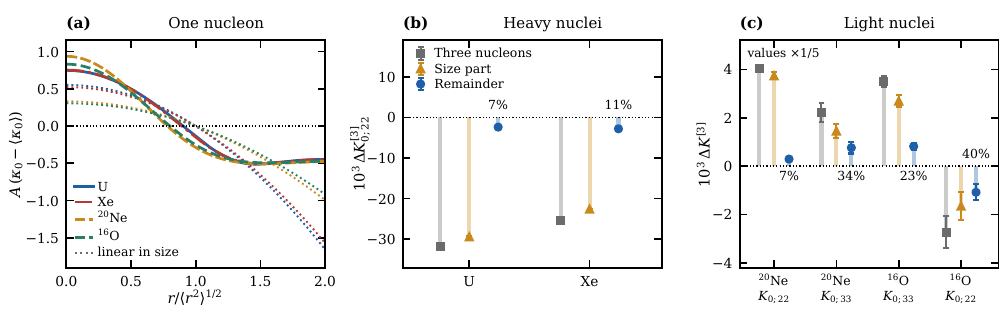}
\caption{Bulk size and remainder. (a) Response $\kappa_0$ to one nucleon at $m=0$, with its mean subtracted and multiplied by $A$, against the transverse radius, and the part linear in the size of the event (dotted, same colors). (b,c) Leading-order contrasts of the three-nucleon term at $m=0$, split according to Eq.~\eqref{eq:Sperp}: (b) $K_{0;22}$, prolate minus oblate for the sizes of U and Xe; (c) light nuclei minus pair-matched ensembles, clustered PGCM for $^{20}$Ne (ensemble A) and for $K_{0;33}$ of $^{16}$O, and VMC for $K_{0;22}$ of $^{16}$O (first partner). The values of $K_{0;22}$ of $^{20}$Ne are multiplied by $1/5$. Percentages give the remainder relative to the three-nucleon term.}
\label{fig:Sbulk}
\end{figure}

\textit{Definition.}---At finite loss we removed the bulk geometry by matching. At leading order the size can be separated directly in the response. How much of $K_{0;22}$ would remain if the opacity responded only to the size of the event? Let $\hat\sigma=\sigma/(A\av{r^2})$ be the relative fluctuation of the mean-square radius, with $\sigma$ as in Eq.~\eqref{eq:SK2}. We introduce the split of $\lambda_J$ by linear regression,
\begin{equation}
\lambda_J=c\,\hat\sigma+\lambda_{\rm rem},\qquad c=\frac{\av{\lambda_J\hat\sigma}}{\av{\hat\sigma^2}},\qquad
K_{0;22}=c\,\frac{\av{\hat\sigma\,|q|^2}}{\av{|q|^2}}+K^{\rm rem}_{0;22},\qquad K^{\rm rem}_{0;22}=\frac{\av{\lambda_{\rm rem}|q|^2}}{\av{|q|^2}},
\label{eq:Sperp}
\end{equation}
with one slope $c$ for the two ensembles of a comparison. The first term is a multiple of the initial-state correlation between size and ellipticity, which the correlation of $v_2^2$ with $[\pT]$ measures~\cite{Bozek2016,Giacalone2020}. The second is uncorrelated with the size of the event and vanishes if $\kappa_0(r)$ is a linear function of $r^2$; in fact $\kappa_0$ is steeper near the center and flattens at the edge [Fig.~\ref{fig:Sbulk}(a)]. For $K_{0;33}$ the triangular moment replaces $q$. For light nuclei the pair density is matched within the accuracy of the inversion, and the strong radial weights enhance the small differences in the one- and two-nucleon terms. We therefore split the three-nucleon term $\Delta K^{[3]}$ alone. The remainder refers to one measure of size; a soft observable with a different radial weight can respond to it.

\begin{figure}[htb]
\centering
\includegraphics[width=\textwidth]{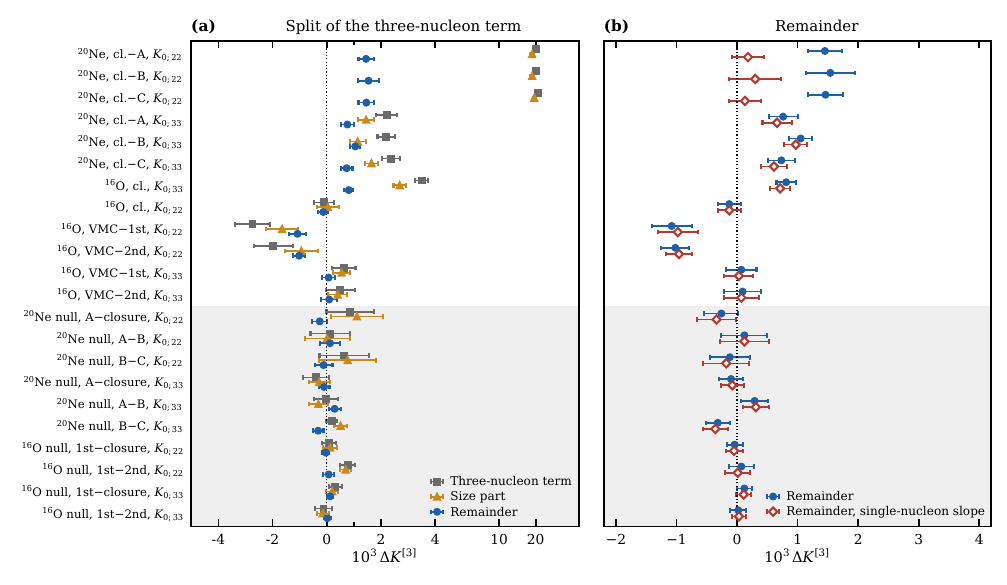}
\caption{Leading contrasts of the three-nucleon term $\Delta K^{[3]}$ at $m=0$ for light nuclei. (a) Split according to Eq.~\eqref{eq:Sperp}; the horizontal scale is logarithmic above 5. (b) Remainder, and the same with the slope of $\kappa_0$ against $r^2$ for single nucleons in place of $c$. Cl.\ denotes clustered PGCM, A--C the matched ensembles of $^{20}$Ne, 1st and 2nd those of VMC. Shaded: null contrasts. Jackknife errors.}
\label{fig:Ssplit}
\end{figure}

\textit{Leading order.}---Applied to U, Xe and $^{20}$Ne, the split shows that the size part dominates $K_{0;22}$ [Figs.~\ref{fig:Sbulk}(b,c) and \ref{fig:Ssplit}]. The remainder is 7--8\% of the prolate--oblate contrast at the size of U, 11\% at that of Xe, and 6--8\% for clustered $^{20}$Ne, at 3.9 or more standard errors for each partner. With the slope of $\kappa_0$ against $r^2$ for single nucleons in place of $c$, the remainder at $m=0$ is larger for the heavy nuclei, 18\% (U) and 19\% (Xe), and compatible with zero for $^{20}$Ne.

\textit{Neon.}---The small share in $K_{0;22}$ of $^{20}$Ne follows from its elongated shape. We expand the weight of the first nucleon in Legendre polynomials $\mathcal P_l$ of its polar angle with respect to the beam. The size $r^2$ contains only $l=0$ and 2, the response $\kappa_0$ all even $l$. About three quarters of the three-nucleon term are radial ($l=0$) and one quarter has $l=2$: configurations with a stronger quadrupole moment also differ in size. The remainder, $(1.4$--$1.7)\times10^{-3}$, adds to a much larger size part. In $K_{0;33}$, to which the elongation contributes little, the three-nucleon term is ten times smaller, $(2.2$--$2.4)\times10^{-3}$, and the remainder is 31--48\% of it [Fig.~\ref{fig:Sbulk}(c)], at 3.2 or more standard errors for each partner and with little dependence on the slope; the null contrasts are within 1.6. The part with $l\ge4$, to which $r^2$ is blind by symmetry, is $-0.3$ in $K_{0;22}$ and $+0.2$ in $K_{0;33}$ of $^{20}$Ne, and $+0.2$ in $K_{0;33}$ of $^{16}$O (PGCM), in units of $10^{-3}$ with errors of 0.03.

\textit{Oxygen.}---In $^{16}$O the resolved three-nucleon terms, $K_{0;33}$ for clustered PGCM and $K_{0;22}$ for VMC, also have a sizable remainder. It is 23\% for PGCM, at 5 standard errors, and 40\% and 52\% for the two VMC partners, at 3.3 and 4.4. With the slope for single nucleons these shares are 20\%, 36\% and 49\%. The null contrasts of the remainder are within 1.1 standard errors. The two VMC partners differ by $(0.77\pm0.28)\times10^{-3}$ in the three-nucleon term, almost entirely through the size part, so that the remainder is the more stable quantity.

\textit{Finite loss.}---The matching of Sec.~\ref{sec:Smatch} is the nonlinear counterpart of this subtraction for the participant medium and selected events. With size, ellipticity and activity matched, 16--23\% (U) and 14--22\% (Xe) of the total is left, depending on the law (Fig.~\ref{fig:Smatch}). In the head-on benchmark of Sec.~\ref{sec:Sparity} the separation is exact: all functions of $Q_{ij}$ agree, and only the opacity fluctuations differ.

\section{Inclusive jets and event statistics}\label{sec:Scounts}
\textit{Angular observable.}---The correlations above need a tagged jet; inclusive jets probe the shape through their direction. In Eq.~\eqref{eq:A}, for jet $j$ let $U=\Rea(e^{2i\phi_j}\epsilon_2^*)$, with $S$ and $Z=|\epsilon_2|^2$ those of its event, and let $Y(\phi)$ be the yield relative to binary scaling. Averages over the jet sample are $\av{F}_j=\av{N_{\rm coll}YF}/\av{N_{\rm coll}Y}$. If $Y$ does not depend on $\phi$, then $\int\dd\phi\,U=0$ in each event, and $\mathcal A_{2;20}=0$ for any weight that depends on the event but not on $\phi$. In data, soft particles provide the flow vector $V_2$ and the event-wise mean transverse momentum $[\pT]$, as in the soft correlation~\cite{Bozek2016,Giacalone2020,ATLAS2023vnpt}, and we propose to measure
\begin{equation}
\mathcal A^{\rm exp}_{2;20}=\frac{\av{\Rea(e^{2i\phi_j}V_2^{a*})\,([\pT]^b-\av{[\pT]^b}_j)}_j}{\sqrt{\av{V_2^aV_2^{b*}}_j\,{\rm var}_j([\pT])}},
\end{equation}
with two rapidity subevents $a,b$, both separated from the jet, and the statistical part of ${\rm var}([\pT])$ removed. The separation avoids self-correlations, which would leave a bias of order $v_2^{\rm jet}\,{\rm cov}(v_2(\pT),\pT)/[N_{\rm ch}v_2\,\sigma([\pT])]$, up to about $10^{-3}$ for $N_{\rm ch}\sim10^3$. Since a smaller source has a larger $[\pT]$, the sign is opposite to that of Eq.~\eqref{eq:A}. If $V_2$ and $[\pT]$ are imperfect linear images of $\epsilon_2$ and $S$, with correlation coefficients $r_2$ and $r_S$, the size is diluted by $r_2r_S$.

\begin{figure}[htb]
\centering
\includegraphics[width=\textwidth]{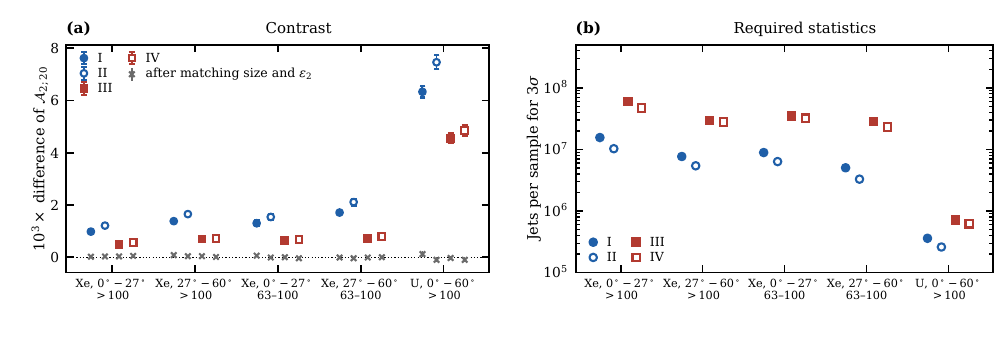}
\caption{(a) Contrasts of $\mathcal A_{2;20}$ between ensembles with identical pair densities, $\beta_2=0.2$, for the laws I--IV of Table~\ref{tab:Slaws} and two windows of jet $\pT$ in GeV; crosses, after both ensembles are given the same distribution of size and ellipticity. (b) Number of jets per sample for $3\sigma$ with the noise of Eq.~\eqref{eq:SVA}, before the additional factor for the statistical fluctuation of $[\pT]$. Xe size: 0--10\%; U size: 0--1\%.}
\label{fig:SA}
\end{figure}

\textit{Estimator and noise.}---The number of jets needed follows from the noise of this observable. Per jet, with $\delta S=S-\av{S}_j$ and $V={\rm var}_j(S)$, the influence function~\cite{Hampel1974} of Eq.~\eqref{eq:A} is $[U\delta S-\av{U}_j\delta S]/\sqrt{\av{Z}_jV}$ up to terms of relative order $\mathcal A_{2;20}$. Two samples of $N$ jets are separated at $3\sigma$ for $N=9(V_1+V_2)/(\Delta\mathcal A_{2;20})^2$, where we obtain
\begin{equation}
V_i\simeq\frac{1}{2\av{Z}_jV}\Big\langle\Big(Z+\frac{\av{Z}}{c}\Big)\Big(\delta S^2+\frac{1-\rho}{\rho}V\Big)\Big\rangle_j .
\label{eq:SVA}
\end{equation}
The factor $\frac12$ is the average over the jet direction, $c=M_{\rm s}\av{v_2^2}$ the flow resolution~\cite{Voloshin2010} with $M_{\rm s}$ particles per subevent, and $\rho=r_S^2$ the reliability of $[\pT]$ as an image of $S$. Figure~\ref{fig:SA}(b) uses $c=3$, which corresponds to central Xe+Xe, $\rho=0.8$ and $r_2=1$. The statistical fluctuation of $[\pT]$ increases the single-jet variance by $1+{\rm var}_{\rm stat}([\pT])/{\rm var}_{\rm dyn}([\pT])$; with $\sigma_{\pT}/\overline{\pT}=0.6$, $N_{\rm ch}=1000$--2000 and a dynamical fluctuation of 1.5\%, this factor is 1.8--2.6 and is included in the numbers of the Letter.

\textit{Results.}---The contrasts that enter this estimate are given in Fig.~\ref{fig:SA}(a) for the full loss law, a $\pT^{-6}$ spectrum with the Jacobian of the shift, and two windows of the observed $\pT$. They follow the triaxiality monotonically and probe the bulk geometry: $S$ and $|\epsilon_2|^2$ account for at least 90\% of them. For Woods--Saxon Xe shapes with $\gamma=27^\circ$ and $33^\circ$, a separate calculation with $m=1$ and $p=1$ gives a difference of $0.86(62)\times10^{-3}$.

\textit{Event counts.}---The required samples can be compared with those of a future run. The number of jets in 0--10\% collisions is~\cite{Miller2007} $N=0.1\,\mathcal L\,\sigma_{\rm AA}\av{T_{\rm AA}}\,\sigma_{\rm jet}R_{\rm AA}$. For Xe+Xe we use $\av{T_{\rm AA}}=12.1$~mb$^{-1}$ and $\sigma_{\rm AA}=5.67$~b~\cite{Loizides2018,CMS2018XeXeRAA}, $R_{\rm AA}=0.55$ (assumed), the $pp$ jet cross section of 0.25~$\mu$b above 100~GeV for radius 0.4 and $|y|<2.8$, read from Ref.~\cite{ATLAS2019jetRAA}, and 9.3--26.6~nb$^{-1}$ for a one-month run~\cite{Waagaard2026}. This gives $(0.9$--$2.5)\times10^7$ jets before trigger and reconstruction losses. The $3\sigma$ separation needs $(1.0$--$4.2)\times10^7$ jets above 100~GeV in the wounded medium and $(0.5$--$1.6)\times10^8$ in the geometric-mean one. For photon--jet events with photon $\pT>100$~GeV we take 69~pb, the number of selected $pp$ events divided by the luminosity in Ref.~\cite{CMS2025girth}, and no nuclear suppression. The same run then contains $(0.4$--$1.3)\times10^4$ such events, while $K^L_{0;22}$ needs $4\times10^5$--$10^7$ with $m=0,1$ at $p=1$; inclusive jets are therefore the first choice. These are estimates, accurate to a factor of a few. Nonflow between the jet and the soft particles, azimuthal acceptance, reaction-plane dependent reconstruction and underlying-event subtraction can also contribute to $\mathcal A_{2;20}$, even without quenching, and are to be controlled in the measurement.

\section{Scope and uncertainties}\label{sec:S8}
We finally summarize which results are exact and which depend on the model. The equality of $p^{(1)}$ and $p^{(2)}$ for the quadrupole ensembles [Eq.~\eqref{eq:EMpair}] and for the benchmark of Sec.~\ref{sec:Sparity} is exact and independent of the collision. The hierarchy of opacity moments is exact for independent nuclei, binary hard production, additive deposition by all nucleons and straight paths, at fixed impact parameter. All quoted errors are numerical standard errors. The spread between NLEFT, VMC and the two PGCM samplings, and between the four loss laws, is larger; the four laws are representative descriptions of the data rather than a confidence region. Medium response, a temperature-dependent coupling, hydrodynamic evolution and detector effects are left for future work. Fixed parameters are $h=d=0.5$~fm, $\tau=0.6$~fm, $\sigma_{NN}=7~{\rm fm}^2$ and gamma shape 1.6. Experimental inputs are the HEPData tables of the ATLAS and ALICE publications, except for the highest $pp$ dijet interval (Sec.~\ref{sec:Slaw}).

\end{document}